\documentclass[11pt]{article}

\usepackage{putex}

\RequirePackage[a4paper,top=30.6mm,bottom=38.6mm,left=34.6mm,right=34.6mm,footskip=1.3cm]{geometry}
\usepackage{setspace}
\usepackage{booktabs}
\usepackage{comment}
\usepackage{caption}
\usepackage{amsmath}
\usepackage{enumerate}
\usepackage{cite}
\usepackage{slashed}
\usepackage[utf8]{inputenc}
\usepackage{rotating}
\usepackage[
colorlinks=true,
linkcolor=black,
urlcolor=blue,
filecolor=black,
citecolor=red,
]{hyperref}

\numberwithin{equation}{section}

\def \< {\left<}
\def \> {\right>}

\newcommand{\be}{\begin{equation}} \newcommand{\ee}{\end{equation}}
\newcommand{\bea}{\begin{eqnarray}}  \newcommand{\eea}{\end{eqnarray}}

\usepackage{amsfonts, amsthm}
\usepackage[english]{babel}
\usepackage{slashed}
\usepackage{mathrsfs}
\usepackage{amssymb}
\usepackage{color}

\begin{document}

	\begin{center}        
		\Huge Towards a holographic interpretation of the Weak Gravity Conjecture
	\end{center}
	
	\vspace{0.7cm}
	\begin{center}        
		{\large  Domenico Orlando$^{1, 2}$\quad and\quad Nicol\`o Petri$^3$}
	\end{center}
	
	\vspace{0.15cm}
	\begin{center}  
		\emph{$\mbox{}^1$INFN, Sezione di Torino, Via Pietro Giuria 1, 10125 Torino, Italy.}\\[.3cm]
		\emph{$\mbox{}^2$Albert Einstein Center for Fundamental Physics Institute for Theoretical Physics,}\\
		 \emph{University of Bern, Sidlerstrasse 5, CH-3012 Bern, Switzerland.}\\[.3cm]
		 \emph{$\mbox{}^3$INFN, Sezione di Milano, Via Celoria 16, 20133 Milano, Italy.}
		\emph{}\\[.2cm]
		e-mails:  \tt domenico.orlando@to.infn.it, \; nicolo.petri@mi.infn.it
	\end{center}
	
	\vspace{1cm}
	
	
	\begin{abstract}

	We study a non-perturbative formulation of the Weak Gravity Conjecture in Anti-de Sitter space using holography. The starting point is a gravity model with a cosmological constant, coupled to a $U(1)$ gauge field and a charged complex scalar with a quartic potential. In this context, we focus on charged boson stars, which are regular, horizonless gravitational solitons. These solutions are particularly relevant to the Weak Gravity Conjecture because their energy-charge relation encodes the self-binding energy of charged particles in AdS. In the holographic CFT, boson stars describe a condensed phase in which a global $U(1)$ symmetry is spontaneously broken. We show how to derive the effective theory of the associated Goldstone mode from bulk fluctuations around the boson star background. This leads to a direct relation between the Goldstone speed of sound and the self-binding energy of charged states in AdS. As a consequence, the positive-binding condition associated with the Weak Gravity Conjecture turns out to be related to the stability of Goldstone fluctuations in the dual CFT.
	
	\end{abstract}
	
	\thispagestyle{empty}
	\clearpage
	
	\tableofcontents
	
	\setcounter{page}{1}

	\section{Introduction}
	\label{sec:intro}

One of the main challenges in quantum gravity is to understand how general properties of the spectrum of a theory constrain the existence and stability of gravitational systems. A particularly important example is provided by extremal charged black holes in flat spacetime. For these solutions, the Weak Gravity Conjecture (WGC) proposes that the existence of at least one superextremal state allows an extremal black hole to decay through a discharge process \cite{Arkani-Hamed:2006emk}.

A natural question is whether a similar property also holds for charged states in Anti-de Sitter spacetime. This question is particularly relevant because AdS vacua are among the best-understood and most controlled backgrounds in string theory. However, formulating the WGC in AdS is highly nontrivial, and it remains unclear whether the conjecture can be expressed as a universal property of the theory.

One difficulty is that the charge-to-mass ratio of an extremal charged black hole in AdS depends on its size. Consequently, this ratio does not provide a universal threshold that a charged particle must satisfy to induce black hole decay. Another difficulty arises when comparing the masses and charges of different states in AdS. Unlike flat spacetime, AdS does not admit conventional asymptotic scattering states because of its conformal boundary. In other words, the AdS geometry produces a natural confining effect, so that contact interactions cannot generally be neglected.

Several proposals have been developed to address these difficulties (see \cite{Nakayama:2015hga,Montero:2016tif,Crisford:2017gsb,Horowitz:2019eum,Aharony:2021mpc,Andriolo:2022hax,Lin:2025wfe,Lin:2025gco} for a non-exhaustive list of references). In this work, we develop the ideas of the {\itshape Positive Binding Energy Conjecture} \cite{Aharony:2021mpc}, which provides an intrinsic formulation of the WGC in terms of the net effect of interactions between charged particles and is particularly well suited to AdS spacetime.
\vspace{1.5mm}\\
{\bf Positive Binding Energy Conjecture \cite{Aharony:2021mpc}:} {\itshape For a (weakly coupled) gravitational theory with a $U(1)$ gauge field, there should exist at least one charged particle in the theory, with charge of order one, which has a non-negative self-binding energy.}\vspace{1.5mm}
\\
For two identical charged particles, the self-binding energy is defined as
\begin{equation}
 \gamma=E_{2p}-2E_p\,,
\end{equation}
where $E_{2p}$ is the energy of the lowest two-particle state and $E_p$ is the energy of a single particle. A positive value of $\gamma$ means that the two-particle state has higher energy than two non-interacting particles, indicating a net repulsive interaction. The conjecture is motivated by the idea of preventing the formation of an arbitrarily large number of charged bound states, which could lead to consistency problems in the theory \cite{Arkani-Hamed:2006emk}.

As shown, for instance in \cite{Fitzpatrick:2011dm,Andriolo:2022hax}, the self-binding energy can be computed perturbatively in a weakly coupled gravitational theory in AdS with a $U(1)$ gauge field. The idea is to start from the spectrum of charged states in a free complex scalar field theory and then include interactions as perturbative corrections to their energies. This approach allows the contributions from contact interactions, gravity, and electromagnetic interaction to be identified separately.

An important feature of gravity in AdS is its holographic description in terms of a dual CFT, which offers a natural setting to investigate the implications of the Positive Binding Energy Conjecture.
The holographic interpretation of the self-binding energy builds on two complementary developments. First, in \cite{Aharony:2021mpc}, the positivity of the binding energy was related to convexity properties of the spectrum of charged operators in the dual conformal field theory. This motivated the more general proposal that convexity should hold in any unitary CFT. However, counterexamples have been found in weakly coupled CFTs \cite{Sharon:2023drx}. Here, we focus instead on strongly coupled holographic CFTs admitting a semiclassical gravity description. Within this class of theories, no counterexamples to the conjecture are currently known.

Second, in \cite{Orlando:2023ljh}, a connection was established between convexity and the consistency of Goldstone boson dynamics in charged states of a CFT. In particular, when the symmetry breaking scale is sufficiently large, the requirement of a consistent Goldstone effective theory imposes a positivity condition on the kinetic term of its fluctuations. This condition implies convexity of the effective action as a function of the chemical potential, which translates into convexity of the energy as a function of charge. The result applies to families of lowest-energy charged states sharing the same realization of the Goldstone boson. More recently, the spectrum of charged operators in CFTs with moduli spaces has been further investigated, with particular focus at the large charge behavior and convexity constraints \cite{Cuomo:2024fuy,Popov:2026ofo}.

Building on these developments, in this work we focus on the semiclassical gravitational description of states dual to charged operators in the CFT. Specifically, we consider {\itshape boson stars}, which are regular, horizonless, charged solutions in AdS. These solitonic configurations are characterized by non trivial radial profiles of the electrostatic potential and a charged scalar field (see \cite{Basu:2010uz,Dias:2011tj,Stotyn:2011ns,Buchel:2013uba,Hu:2012dx,Dias:2016pma,Arias:2016aig,Guo:2020bqz,Liu:2020uaz,Ishii:2024pnh} for a non-exhaustive list of references on boson stars in AdS).

We construct an explicit example of such a solution perturbatively, in a gravitational model with a cosmological constant, coupled to a $U(1)$ gauge field and a charged scalar field with a quartic potential. Following the techniques developed in \cite{Basu:2010uz,Dias:2011tj,Ishii:2024pnh}, we perform an expansion in the small backreaction regime. We show that with an appropriate scaling of the bulk couplings, this regime precisely describe a semiclassical boson star containing a large number of charged quanta.

Our interest in these configurations is motivated by their thermodynamic and holographic properties. From a thermodynamic perspective, boson stars have no horizon, so the temperature can consistently be set to zero. Their local thermodynamic stability can then be studied in the grand canonical ensemble by considering charge fluctuations at fixed chemical potential. Our first result is to show that this stability is governed by the same combination of couplings that determines the self-binding energy, which for our specific model were computed in \cite{Andriolo:2022hax}. More precisely, at leading order in the perturbative expansion in the charge of the star, we find a relation of the form
\begin{equation}
 \frac{d^2E}{dQ^2}\sim\gamma+O(Q)\,,
\end{equation}
where $E$ and $Q$ denote the energy and charge per unit solid angle, and $\gamma$ is the self-binding energy of a charged particle in AdS. In particular, positive self-binding energy implies that the energy is locally convex as a function of charge, ensuring stability against charge fluctuations in the grand canonical ensemble. This feature was also observed in \cite{Ishii:2024pnh}, where the thermodynamic stability of charged solitons in AdS was discussed in relation to the WGC, although contact quartic interactions were not included.

We then turn to the holographic interpretation of the boson star. According to the holographic dictionary, these configurations can be interpreted in terms of spontaneous breaking of the global $U(1)$ symmetry of the dual CFT. In particular, the normalizable profile of the charged scalar field corresponds to a nonvanishing expectation value of the dual charged operator in the absence of an explicit source. From this perspective, our boson star solutions admit a interpretation as holographic superfluids. For these configurations the spontaneous breaking of the global $U(1)$ symmetry gives rise to a Goldstone mode, as described in the framework of holographic superfluidity \cite{Gubser:2008px,Hartnoll:2008vx,Herzog:2008he,Herzog:2009md}.

To develop this interpretation, we study linearized fluctuations around the boson star background, focusing on the dynamics of the phase of the charged scalar field. Starting from the ideas and methodologies developed in \cite{Nickel:2010pr,Nicolis:2013lma,deBoer:2015ija,Esposito:2017qpj,Esposito:2016ria}, we identify the corresponding holographic Goldstone mode and derive its two-derivative effective action directly from the bulk gravitational theory.

Our main result is a direct connection between the self-binding energy of charged particles in AdS and the dynamics of the holographic Goldstone mode. We find that the same combination of couplings governing the self-binding energy also determines the speed of sound of the Goldstone fluctuations. At leading order in the charge of the boson star, we obtain
\begin{equation}
c_s^2\sim\gamma Q+O(Q^2),
\end{equation}
where $\gamma$ is the self-binding and $c_s^2$ is the squared speed of sound. This relation implies that positive self-binding energy is associated with stable Goldstone fluctuations, whereas negative self-binding energy signals an instability in the holographic Goldstone mode.

To establish whether this relation provides a necessary and sufficient condition for the stability of the boson star, a complete analysis of the coupled radial, gauge, and gravitational fluctuations would be required.\footnote{Similar limitations also arise in purely EFT constructions. See, for instance, \cite{Cohen:2025skq}.} Nevertheless, our derivation of the two-derivative effective action for the Goldstone phase establishes a direct connection between the self-binding energy of charged particles in AdS and the low-energy dynamics of the dual theory, providing a starting point for a more complete investigation of the fluctuation spectrum.

The paper is organized as follows. In Section \ref{sec:bosonstar}, we introduce the gravitational model and construct the boson star solutions perturbatively. In Section \ref{sec:condensate}, we discuss the condensate interpretation of these solutions and study their thermodynamic properties, relating the emergence of the condensate and its stability to the self-binding energy. In Section \ref{sec:holographicGoldstone}, we derive the effective action for the holographic Goldstone mode and establish the relation between its speed of sound and the self-binding energy. Finally, in Subsection~\ref{sec:GoldstoneValidity} we discuss the validity
of the Goldstone description, and the role of large-$N$ and large charge limits.

\section{The gravitational setup: boson stars in AdS}\label{sec:bosonstar}

In this section we introduce the gravitational setup and the boson star
solution that will be used in the rest of the paper. We first specify the
Einstein-Maxwell theory coupled to a charged scalar field. We then describe the main solutions relevant for our analysis, with particular emphasis on regular,
horizonless charged configurations in global AdS, also knwon as boson stars.

We then construct an explicit boson star solution perturbatively in a
parameter $\epsilon$ associated with the scalar field. We finally analyze the solution at the center of the space and at
the AdS boundary, extracting the mass, chemical potential and charge of the star. These quantities will be used
in the thermodynamic and fluctuation analysis of the following sections.

\subsection{The gravity model}

We consider gravity in four dimensions coupled to a $U(1)$ gauge field and a complex scalar $\Phi$. The action is
\begin{equation}\label{mainaction}
S=\int d^4x\,\sqrt{-g}\,\left(\frac{1}{2\kappa^2}\left(R+\frac{6}{L^2}\right)-\frac14\,F_{\mu\nu}F^{\mu\nu}-(D_\mu \Phi)(D^\mu\Phi)^*-V\right),
\end{equation}
where $L$ is the AdS radius and $\kappa^{-2}=M_4^2$ is the gravitational coupling. The field strengths are given by $F_{\mu\nu}=\partial_\mu A_\nu-\partial_\nu A_\mu$. The complex scalar $\Phi$ is charged under a $U(1)$ symmetry gauged by the vector field $A_\mu$. The covariant derivative and the scalar potential are
\begin{equation}
D_\mu\Phi=\partial_\mu\Phi-iqA_\mu\Phi,\qquad \qquad
V=m^2\Phi\Phi^*+\lambda(\Phi\Phi^*)^2\,,
\end{equation}
where the parameters $m$ and $q$ denote, respectively, the mass and the $U(1)$ charge of the scalar field $\Phi$, while $\lambda$ is the coupling of the quartic interaction\footnote{In our conventions $[q]=1\,, [\lambda]=1\,, [m]=L^{-1}\,, [\kappa]=L$ and $[\Phi]=[A_\mu]=L^{-1}$, so every term in the action has dimension $L^{-4}$}.
The equations of motion following from \eqref{mainaction} are
\begin{equation}
D_\mu D^\mu\Phi-m^2\Phi-2\lambda|\Phi|^2\Phi=0,
\label{eq:scalar-eom}
\end{equation}
\begin{equation}
\nabla_\mu F^{\mu\nu}-iq\left[\Phi^*D^\nu\Phi-\Phi(D^\nu\Phi)^*\right]=0,
\label{eq:maxwell-eom}
\end{equation}
and
\begin{equation}
G_{\mu\nu}-\frac{3}{L^2}g_{\mu\nu}=\kappa^2T_{\mu\nu},
\label{eq:einstein-eom}
\end{equation}
where
\begin{equation}
\begin{split}
T_{\mu\nu}={}&F_{\mu\rho}F_\nu{}^\rho-\frac14g_{\mu\nu}F^2
+(D_\mu\Phi)(D_\nu\Phi)^*+(D_\nu\Phi)(D_\mu\Phi)^*\\
&-g_{\mu\nu}(D_\rho\Phi)(D^\rho\Phi)^*-g_{\mu\nu}V(\Phi).
\end{split}
\label{eq:stress}
\end{equation}
It is convenient to work in the gauge in which the scalar field is real, namely $\Phi=\rho$. The action then becomes
\begin{equation}\label{model}
S=\int d^4x\,\sqrt{-g}\,\left(\frac{1}{2\kappa^2}\left(R+\frac{6}{L^2}\right)-\frac14\,F^2-(\partial\rho)^2-q^2\rho^2A^2-V(\rho)\right),
\end{equation}
where
\begin{equation}\label{higgspotential}
V(\rho)=m^2\rho^2+\lambda\rho^4.
\end{equation}
The equations of motion derived from the action \eqref{model} are the Klein--Gordon equation
\begin{equation}
\nabla^2\rho-q^2\rho A^2-m^2 \rho-2\lambda \rho^3=0,
\label{scalarEOMReal}
\end{equation}
the Maxwell equation
\begin{equation}\label{maxwellscalar}
\nabla_\mu F^{\mu\nu}-2q^2\rho^2A^\nu=0,
\end{equation}
and the Einstein equations
\begin{equation}
\begin{split}\label{einstein}
R_{\mu\nu}&-\frac12g_{\mu\nu}R-\frac{3}{L^2}g_{\mu\nu}
-2\kappa^2\left(\partial_\mu\rho\,\partial_\nu\rho-\frac12g_{\mu\nu}(\partial\rho)^2\right)
-2\kappa^2q^2\rho^2\left(A_\mu A_\nu-\frac12g_{\mu\nu}A^2\right)\\
&-\kappa^2\left(F_{\rho\mu}F^\rho_{\ \nu}-\frac14g_{\mu\nu}F^2\right)
+\kappa^2g_{\mu\nu}V=0.
\end{split}
\end{equation}
The scalar mass satisfies the standard relation $m^2L^2=\Delta(\Delta-3)$.
For simplicity, in this paper we choose the standard quantization and focus on a scalar operator of conformal dimension $\Delta=2$, corresponding to a scalar field with mass
\begin{equation}
\Delta=2 \qquad \longrightarrow \qquad m^2=-\frac{2}{L^2}.
\end{equation}
We point out that even if the scalar is tachyonic, its mass lies above the BF bound. Let's briefly discuss the main solutions within this theory.
\vspace{2mm}
\\
{\bfseries AdS vacua:}
For $\lambda>0$, the scalar potential has two minima at $\rho=\pm\frac{1}{L\sqrt{\lambda}}$ and one local maximum at $\rho=0$. The AdS vacuum with $\rho=0$ is described in global coordinates by the standard metric
\begin{equation}\label{globalAdS}
ds^2=-\left(1+\frac{r^2}{L^2}\right)dt^2+\frac{dr^2}{1+\frac{r^2}{L^2}}+r^2ds_{S^2}^2.
\end{equation}
The equations of motion are solved by $\rho=0$ together with a constant electrostatic potential $A_t=\mu$. Since $F_{\mu\nu}=0$ and $\rho=0$, the gauge field does not contribute to the energy-momentum tensor, and the geometry is therefore the AdS vacuum with radius $L$. A second class of AdS vacua is obtained for $\rho=\pm\frac{1}{L\sqrt{\lambda}}$ and $A=0$. The corresponding AdS radius differs from $L$, since the scalar potential contributes to the effective cosmological constant. For $\lambda<0$, the scalar potential is unbounded from below, with $\rho=0$ as its only stationary point. Since we will perform a perturbative analysis around the AdS vacuum at $\rho=0$, our results will apply to both positive and negative values of $\lambda$.
\vspace{2mm}
\\
{\bfseries Black holes:} A very important class of solutions is given by the Reissner--Nordström--AdS black holes,
\begin{equation}
\begin{split}
&ds^2=-f(r)dt^2+\frac{dr^2}{f(r)}+r^2ds_{S^2}^2\,,\\
&f(r)=1+\frac{r^2}{L^2}-\frac{M}{r}+\frac{\kappa^2Q^2}{2r^2},\\
&A_t=\mu-\frac{Q}{r},\qquad \rho=0.
\end{split}
\end{equation}
The event horizon is located at the largest positive root $r=r_h$ of the metric function. The chemical potential is identified with the electrostatic potential between the AdS boundary and the event horizon,
$\mu=A_t(\infty)-A_t(r_h)$.
Since the gauge field is defined only up to an additive constant, we can then fix the residual gauge freedom by imposing $A_t(r_h)=0$, so that $\mu=A_t(\infty)$.
\vspace{2mm}
\\
{\bfseries Hairy black holes:} Charged black hole solutions characterized by a non-trivial scalar profile outside the event horizon. They can arise when the Reissner--Nordstr\"om--AdS black hole becomes unstable against the condensation of the charged scalar field. The resulting solution carries part of its charge in the black hole and part in the scalar condensate surrounding it.
\vspace{2mm}
\\
{\bfseries Boson stars:} Regular, horizonless solutions supported by a non-trivial profile for a charged scalar field. Since there is no event horizon, regularity does not impose the vanishing of $A_t$ at any finite radius. The chemical potential is therefore directly specified by the asymptotic value of the electrostatic potential, $\mu=A_t(\infty)$.

\subsection{Perturbative boson star solutions}\label{sec:bosonstarsolution}

The explicit construction of boson star solutions is generally complicated. For this reason, these solutions are commonly constructed perturbatively. In this section, we obtain an example of such a solution by applying the perturbative techniques developed in \cite{Basu:2010uz,Dias:2011tj,Ishii:2024pnh}. The existence of the full spacetime solution can be the checked with a numerical shooting.

We start with a static and spherically symmetric Ansatz
\begin{equation}
\begin{split}\label{BosonStarAnsatz}
ds^2&=-f(r)dt^2+h(r)dr^2+r^2ds_{S^2}^2\,,\\
A&=\psi(r)dt\,,\\
\Phi&=\rho(r)\,,
\end{split}
\end{equation}
where the RN black hole is recovered by setting $\rho=0$ and imposing $h=f^{-1}$.
The procedure consists in expanding the functions $f$, $h$, $\psi$, and $\rho$ in a parameter $\epsilon$ of dimension $L^{-1}$ and solving the equations of motion order by order. At fixed couplings, $\epsilon L\ll1$ is sufficient for perturbative control. More generally, the corrections are controlled by the combinations
\begin{equation}\label{eq:smallStarControl}
\kappa^2\epsilon^2\ll1,\qquad q^2L^2\epsilon^2\ll1,\qquad |\lambda|L^2\epsilon^2\ll1.
\end{equation}
 We impose regularity at $r=0$ and, at the AdS boundary, fix the boundary metric and require the scalar source to vanish. Beyond leading order, we define the parameter $\epsilon$ by the coefficient of the normalizable scalar falloff,
\begin{equation}\label{eq:epsilonBoundaryNormalization}
\epsilon=\lim_{r\to\infty}\frac{r^2}{L^2}\rho(r).
\end{equation}
Our perturbative Ansatz is the following
\begin{equation}
\begin{split}\label{pertAnsaz}
f(r)&=1+\frac{r^2}{L^2}+\epsilon^2f_2(r)+\epsilon^4f_4(r)+O(\epsilon^6),\\
h(r)&=\frac{1}{1+r^2/L^2}+\epsilon^2h_2(r)+\epsilon^4h_4(r)+O(\epsilon^6),\\
\psi(r)&=\mu_c+\epsilon^2\psi_2(r)+\epsilon^4\psi_4(r)+O(\epsilon^6),\\
\rho(r)&=\epsilon\rho_1(r)+\epsilon^3\rho_3(r)+O(\epsilon^5)\,.
\end{split}
\end{equation}
We notice that with the normalization $\rho_1(0)=1$, one has $\rho(0)=\epsilon+O(\epsilon^3)$, which makes manifest that $\epsilon$ measures the magnitude of the scalar profile. The metric and gauge field contain only even powers of $\epsilon$ because the scalar enters the Einstein and Maxwell equations through quadratic combinations.

At order $\epsilon$, the scalar equation on the AdS background is
\begin{equation}
\partial_r\left[r^2\left(1+\frac{r^2}{L^2}\right)\rho_1'\right]
-r^2\left(m^2-\frac{q^2\mu_c^2}{1+\frac{r^2}{L^2}}\right)\rho_1=0.
\label{eqrho1}
\end{equation}
For $m^2=-2/L^2$, the regular and normalizable solution is
\begin{equation}
\rho_1(r)=\frac{1}{1+\frac{r^2}{L^2}}\,.
\label{solrho1}
\end{equation}
Evaluating this profile into \eqref{eqrho1} gives
\begin{equation}
q^2\mu_c^2L^2=4
\qquad\Longrightarrow\qquad
\mu_c=\frac{2}{qL}\,,
\label{muc}
\end{equation}
where we selected the positive root and assumed $q>0$. The scalar profile $\rho_1$ corresponds to the lowest-energy normalizable state in global AdS for $\Delta=2$. More generally, the construction can be extended to arbitrary $\Delta$ and higher scalar modes, whose energies are $E_{p,\ell}=(\Delta+2p+\ell)/L$, with $p,\ell=0,1,\ldots$. In the presence of a constant electrostatic potential $A_t=\mu$, these modes become static when $q\mu=E_{p,\ell}$. We point out that neither the quartic scalar interaction nor the gravitational backreaction contributes at this linearized order. Therefore, at leading order in $\epsilon$, the boson star considered here is described by the lowest-energy mode of the charged scalar field on a fixed AdS background, with $\Delta=2$, $p=\ell=0$, and $\mu=\mu_c$.
At order $\epsilon^2$, the corrections to the metric are
\begin{equation}
\begin{split}
\kappa^{-2}f_2(r)&=-
\frac{\frac rL+\left(1+\frac{r^2}{L^2}\right)\arctan\left(\frac rL\right)}
{\frac rL\left(1+\frac{r^2}{L^2}\right)},\\
\kappa^{-2}h_2(r)&=-
\frac{\frac rL-\left(1+\frac{r^2}{L^2}\right)\arctan\left(\frac rL\right)}
{\frac rL\left(1+\frac{r^2}{L^2}\right)^3}.
\end{split}
\end{equation}
The corresponding correction to the electrostatic potential is
\begin{equation}
\psi_2(r)=
\frac{qL\left(1+\frac{5r^2}{L^2}\right)}{8\left(1+\frac{r^2}{L^2}\right)}
-\frac{\kappa^2}{2qL}
-\frac{qL^2}{2r}\arctan\left(\frac rL\right)
+\frac{\lambda L}{4q}\,.
\label{psi2sol}
\end{equation}
The solutions for $f_4, h_4, \psi_4, \rho_3$, obtained by solving the equations of motion at orders $\epsilon^3$ and $\epsilon^4$, are lengthy and are therefore not displayed here. The constant part of $\psi_2$ is determined by requiring a regular, source-free solution of the scalar equation at order $\epsilon^3$. At higher orders, the convention \eqref{eq:epsilonBoundaryNormalization} removes the freedom to add a multiple of $\rho_1$ to the scalar corrections. The constant in the chemical potential at order $\epsilon^4$ is fixed by the scalar equation at order $\epsilon^5$ and is not needed below.

Let's present here the behavior of the boson star solution at the center and at the AdS boundary. Near $r=0$, the solution takes the form
\begin{equation}
\begin{split}
f(r)&=[1-2\kappa^2\epsilon^2+O(\epsilon^4)]
+\frac{r^2}{L^2}\left[1+\frac{4}{3}\kappa^2\epsilon^2+O(\epsilon^4)\right]
+O(r^4,\epsilon),\\
h(r)&=1+\frac{r^2}{L^2}\left[-1+\frac{2}{3}\kappa^2\epsilon^2+O(\epsilon^4)\right]
+O(r^4,\epsilon),\\
\psi(r)&=\left[\mu_c+\left(-\frac{\kappa^2}{2qL}-\frac{3qL}{8}+\frac{\lambda L}{4q}\right)\epsilon^2+O(\epsilon^4)\right]
+O(r^2,\epsilon),\\
\rho(r)&=\left[\epsilon+O(\epsilon^3)\right]+O(r^2,\epsilon)\,,
\end{split}
\label{starSolCore}
\end{equation}
where with the notation $O(r^4,\epsilon)$ we indicate that the $O(r^4)$ order is expanded in $\epsilon$. We point out that all the functions are finite at the center and their first radial derivatives vanish.

At large $r$, the solution has the standard asymptotically AdS form
\begin{equation}
\begin{split}
f(r)&=1+\frac{r^2}{L^2}-\frac{M}{r}+\frac{\kappa^2Q^2}{2r^2}
+O(r^{-3})\,,\qquad \qquad h(r)=\frac{L^2}{r^2}-\frac{L^4}{r^4}+O(r^{-5}),\\
\psi(r)&=\mu-\frac{Q}{r}+O(r^{-3}),\\
\rho(r)&=\frac{L^2\epsilon}{r^2}+O(r^{-4})\,,
\end{split}
\label{starSolAsym}
\end{equation}
where the scalar falloff is the normalizable one associated with an operator of conformal dimension $\Delta=2$. In the above expansion we introduced the mass parameter $M$, the chemical potential $\mu$ and the charge of the soliton $Q$. These quantities are defined by $\epsilon$ expansions as follows
\begin{equation}
\begin{split}\label{StarPar}
M&\equiv-\lim_{r\rightarrow +\infty}r\left[f(r)-1-\frac{r^2}{L^2}\right]=\frac{\pi L\kappa^2}{2}\epsilon^2+M_4\epsilon^4+O(\epsilon^6),\\
\mu&\equiv\lim_{r\rightarrow +\infty}\psi(r)=\mu_c+\left(\frac{5qL}{8}-\frac{\kappa^2}{2qL}+\frac{\lambda L}{4q}\right)\epsilon^2
+\mu_4\epsilon^4+O(\epsilon^6),\\
Q&\equiv\lim_{r\rightarrow +\infty}r^{2}\partial_r\psi(r)=\frac{\pi qL^2}{4}\epsilon^2+Q_4\epsilon^4+O(\epsilon^6),
\end{split}
\end{equation}
where $E=M/\kappa^2$ is the boson-star energy\footnote{The standard relation is $E=4\pi M/\kappa^2$. In this work, for simplicity of notation we absorb the factor $4\pi$ into the normalization of the energy and the charge.}. 
For completeness, we write here also the coefficients at $O(\epsilon^4)$,
\begin{equation}
\begin{split}
M_4&=\frac{\pi L\kappa^2}{192}
\left[4(-61+8\pi^2)\kappa^2
+L^2\left((65-8\pi^2)q^2+2\lambda\right)\right],\\
Q_4&=\frac{\pi qL^2}{192}
\left[4(4\pi^2-29)\kappa^2
+L^2\left((25-4\pi^2)q^2-2\lambda\right)\right]\,,
\end{split}
\label{4orderQ}
\end{equation}
while the coefficient $\mu_4$ is determined by the scalar equation at order $\epsilon^5$, and will not be needed here. The values of $M_4$ and $Q_4$ correspond to the amplitude convention \eqref{eq:epsilonBoundaryNormalization}. 
Finally, we can invert the last relation in \eqref{StarPar}, namely $Q=\frac{\pi qL^2}{4}\epsilon^2+O(\epsilon^4)$, obtaining the energy--charge relation
\begin{equation}\label{eq:BSEnergyCharge}
 E(Q)=\frac{2Q}{qL}
 +\frac{1}{4\pi q^2L}\left(5q^2-\frac{4\kappa^2}{L^2}+2\lambda\right)Q^2+O(Q^3),
\end{equation}
whose coefficients are now given by a perturbative expansion in the charge $Q$. In the next section, we will analyze equation \eqref{eq:BSEnergyCharge} in detail and discuss its thermodynamic interpretation.

\section{Boson stars as gravitational condensates}\label{sec:condensate}

In this section we study the thermodynamic properties of the boson star solutions discussed above. Our aim is to determine whether the star configuration is favored over the AdS vacuum and whether it is locally stable against charge variations. We work at zero temperature, which is a consistent choice for these horizonless solutions. At fixed chemical potential $\mu=\psi(\infty)$, the thermodynamically preferred configuration minimizes the grand-canonical potential with respect to charge variations,
\begin{equation}
\Omega(Q; \mu)=E(Q)-\mu Q\qquad \text{with} \qquad \frac{dE}{dQ}=\mu
\end{equation}
where the second relation is the condition for stationarity under charge variations.

Let's first investigate whether the AdS vacuum is a local minimum of the grand-canonical potential. To this end, we consider the effect of adding a scalar particle with energy $E_0$ and positive charge $q$ to the lowest-energy mode, while keeping the chemical potential $\mu$ fixed. Neglecting interactions, the change in the total grand-canonical potential is $\Delta\Omega_{\mathrm{tot}}=E_0-q\mu$. For a fixed value $\mu<\mu_c=E_0/q$, this change is positive. At $\mu=\mu_c$, it vanishes. For a fixed value $\mu>\mu_c$, it is negative, so adding positive scalar charge lowers the grand-canonical potential. The AdS vacuum is then no longer a local thermodynamic minimum in this direction. We stress that this is a statement about grand-canonical stability, not a demonstration of dynamical stability at fixed charge.

As we saw in the previous section, the critical value $\mu=\mu_c$ has a direct counterpart in the bulk equations. At this value, the linearized scalar equation admits the regular and normalizable static mode $\rho_1(r)$ introduced in \eqref{solrho1}. At $O(\epsilon)$, the scalar field has the profile $\rho_1(r)$, while the geometry remains AdS. At higher orders, the scalar field backreacts on the metric and the gauge potential $A_t$, giving the perturbative boson star solution.

We can interpret the boson star as the semi-classical description of a scalar condensate in which the AdS lowest-energy mode is macroscopically occupied. The condensate backreacts on the AdS geometry and the gauge field, with these effects described perturbatively in $\epsilon$.

To test the local thermodynamic stability of a boson star, we examine the quadratic variation of $\Omega$ at fixed $\mu$. A strictly positive quadratic variation requires $\frac{d^2E}{dQ^2}>0$, where the derivatives of $E(Q)$ are evaluated along the boson star solutions through the relation \eqref{eq:BSEnergyCharge}. Our main result is that, at leading order in a perturbative expansion in the boson star charge $Q$, the quadratic variation of the star energy is proportional to the self-binding energy $\gamma$ of a charged particle in AdS. We will obtain the relation
\begin{equation}
 \frac{d^2E}{dQ^2}=\frac{4\pi}{q^2}\,\gamma+O(Q)\,,
\end{equation}
where $E$ is the star energy per unit solid angle and $Q$ is the corresponding charge parameter.
The exact expression of $\gamma$ is derived in \cite{Andriolo:2022hax} for the four-dimensional gravity model considered in this work \eqref{mainaction}. Positive self-binding energy therefore ensures local thermodynamic stability against charge variations. This connection was already observed in the thermodynamic analysis of \cite{Ishii:2024pnh}.

Finally, we stress that this criterion concerns only charge variations at fixed chemical potential. It does not establish that the boson star is the globally preferred configuration at fixed charge, nor does it prove complete dynamical stability. Determining whether it has the lowest energy at fixed charge requires a separate comparison with other configurations carrying the same charge, including black holes (see, e.g., \cite{Arias:2016aig,Liu:2020uaz,Ishii:2024pnh}). A complete analysis of dynamical stability would require a complete study of perturbations around the boson star solution.

In the following, we evaluate perturbatively the grand-canonical potential of our boson star solution. We will show explicitly that the quadratic contribution identifies the critical chemical potential $\mu_c$, while the quartic contribution captures the leading effects of scalar interactions and backreaction. As we will see, the quartic term establishes the relation between the convexity of $E(Q)$ and the self-binding energy.

\subsection{The boson star action and its grand potential}

We begin our analysis by expanding the action \eqref{mainaction}
around the AdS vacuum using the perturbative Ansatz \eqref{pertAnsaz}.
Our aim is to study how the action depends on the chemical potential,
which we therefore keep arbitrary at this stage. More precisely, we take
$\psi(r)=\mu+O(\epsilon^2)$, where $\mu$ is the boundary value of the
gauge potential.

At $O(\epsilon)$, the scalar field propagates on global AdS.
Requiring the scalar profile of Section~\ref{sec:bosonstarsolution}
to satisfy the linearized scalar equation fixes the leading chemical
potential to $\mu_c$. The boson star
branch emerges at this value. The scalar field backreacts on the
metric and the gauge field starting at $O(\epsilon^2)$.

To evaluate the action on an asymptotically AdS background, we
introduce a radial cutoff $\varepsilon$ to regulate the divergences. Following
the standard prescription for holographic renormalization, we supplement
the bulk action with the Gibbons--Hawking--York (GHY) term and local
boundary counterterms. The renormalized action is then \cite{Balasubramanian_1999,de_Haro_2001}
\begin{equation}
\begin{split}
S_{\mathrm{ren}}=\lim_{\varepsilon\to\infty}\Bigg[
&S_{\mathrm{bulk}}(\varepsilon)
+\frac{1}{\kappa^2}\int_{r=\varepsilon}d^3x\,\sqrt{-\gamma}
\left(\mathcal K-\frac{2}{L}-\frac{L}{2}\mathcal R[\gamma]\right)\\
&-\frac{1}{L}\int_{r=\varepsilon}d^3x\,\sqrt{-\gamma}\,|\Phi|^2
\Bigg],
\end{split}
\end{equation}
where $S_{\mathrm{bulk}}(\varepsilon)$ is the bulk action \eqref{mainaction}
integrated over $0\leq r\leq\varepsilon$, and $\gamma$ is the metric
induced on the cutoff surface $r=\varepsilon$. Here $\mathcal K$ is the
trace of the extrinsic curvature computed with the outward-pointing unit
normal, and $\mathcal R[\gamma]$ is the Ricci scalar of the induced metric.
In the first boundary integral, the term proportional to $\mathcal K$
is the GHY term, and the remaining two terms
are the gravitational counterterms. The second boundary integral is
the scalar counterterm. The Maxwell action requires no counterterm
for these boundary conditions.

With the counterterms given above, the renormalized on-shell action
of the global AdS vacuum vanishes. Therefore, the expansion of the renormalized
action begins at $O(\epsilon^2)$. We obtain the following result
\begin{equation}
\begin{split}
&S_{\mathrm{ren}}=\epsilon^2 S_2+\epsilon^4 S_4+O(\epsilon^6),\\
&S_2=\int dt\,d\Omega_2\,K(\mu,\rho_1),\\
&S_4=\int dt\,d\Omega_2\,B(f_2,h_2,\psi_2,\rho_1,\rho_3).
\end{split}
\label{actionExpansion}
\end{equation}
Let's derive the $O(\epsilon^2)$ coefficient. Although the corrections $f_2$, $h_2$, and $\psi_2$ begin at $O(\epsilon^2)$, they do not contribute to $S_2$. At this order, the bulk gravitational
term is a total derivative. Regularity at $r=0$ sets the
contribution at the center to zero. At infinity, the bulk gravity action
contributes $\pi L/4$ per unit time and solid angle, the GHY term
contributes $-3\pi L/4$, and the gravitational counterterms contribute
$\pi L/2$. Their sum vanishes. The leading gauge field is constant\footnote{At leading order, the Maxwell equation is $\partial_r(r^2\partial_rA_t^{(0)})=0$, whose general solution is $A_t^{(0)}(r)=c_1+c_2/r$. Regularity at $r=0$ requires $c_2=0$, while the boundary condition fixes $c_1=\mu$. Since the scalar field enters the action quadratically and its leading contribution is $\rho=\epsilon\rho_1+O(\epsilon^3)$, the expansion of $S_{\text{ren}}$ contains no term at $O(\epsilon)$.} and has vanishing field strength. Consequently, the Maxwell kinetic term involving $\psi_2$ starts at $O(\epsilon^4)$. Moreover, any coupling of $f_2$, $h_2$, or $\psi_2$ to the scalar sector is multiplied by $\rho^2=O(\epsilon^2)$ and therefore also contributes only from $O(\epsilon^4)$. Finally, the scalar counterterm also gives no
finite contribution to $S_2$, since the source-free falloff for $\rho$, implies that the scalar counterterm goes like
$\varepsilon^2\,(1+\varepsilon^2/L^2)^{1/2}\,\rho_1(\varepsilon)^2=O(\varepsilon^{-1})$.

From these arguments it follows that the quadratic action $S_2$ depends only on the leading scalar profile $\rho_1(r)$ and on the constant electrostatic potential $\mu$. We obtain the following result
\begin{equation}
K(\mu,\rho_1)
=-\int_0^\infty dr\,r^2
\left[
\left(1+\frac{r^2}{L^2}\right)(\rho_1')^2
+\left(m^2-\frac{q^2\mu^2}{1+r^2/L^2}\right)\rho_1^2
\right].
\label{Kfunctional}
\end{equation}

At $O(\epsilon^4)$ in \eqref{actionExpansion}, the coefficient
$B(f_2,h_2,\psi_2,\rho_1,\rho_3)$ controls the leading interaction
energy of the star. Inserting the radial profiles and performing the
radial integral, one can show that $B$ is a constant at fixed chemical
potential. Along the boson star solution, $\mu-\mu_c=O(\epsilon^2)$
by \eqref{StarPar}, so any smooth variation of $B$ with $\mu$ affects
$\epsilon^4 B$ only at $O(\epsilon^6)$. We can therefore use its
value at $\mu_c$ throughout the quartic-order calculation and write
$B\equiv B(\mu_c)$.

Having determined the perturbative expansion of the renormalized action, we now turn to its thermodynamic interpretation. Near the critical point, following the standard Euclidean prescription, we introduce the grand potential of the boson star per unit solid angle as
\begin{equation}
\begin{split}\label{StarGranCanPot}
\Omega(\epsilon;\mu)=-\frac{S_{\mathrm{ren}}}{4\pi\,\Delta t}=-\epsilon^2 K(\mu,\rho_1)-\epsilon^4 B
+O(\epsilon^6),
\end{split}
\end{equation}
where $\Delta t$ is the Lorentzian coordinate time interval. The subtraction of the AdS vacuum contribution is implicit, since its renormalized action vanishes.



The boson star solution is obtained by imposing stationarity of $\eqref{StarGranCanPot}$ with respect to $\epsilon$ at fixed $\mu$. This can be understood interpreting the expansion of $\Omega(\epsilon;\mu)$ as an effective Landau-Ginzburg potential for the scalar amplitude $\epsilon$, which plays the role of an order parameter. In this effective description, $\epsilon$ is allowed to vary independently of the fixed chemical potential $\mu$, and its equilibrium value is determined by the stationarity condition
\begin{equation}\label{OmegaMincmq}
\frac{\partial\Omega}{\partial\epsilon}\biggl|_\mu=-2K \epsilon-4B \epsilon^3\qquad \longrightarrow \qquad \epsilon^2_* =-\frac{K(\mu,\rho_1)}{2B}\,,
\end{equation}
where in the second relation we retained the terms down $O(\epsilon^4)$.
The grand potential evaluated on the boson star solution is therefore obtained by substituting the equilibrium amplitude $\epsilon_*$ in \eqref{StarGranCanPot}. At leading order in $\epsilon$, this gives the following,
\begin{equation}\label{OmegaCritical}
\Omega(\epsilon_*;\mu)
=\frac{K(\mu,\rho_1)^2}{4B}\,.
\end{equation}
In what follows, we study the behavior of $\Omega(\epsilon_*;\mu)$ near the critical chemical potential $\mu_c$, defined in \eqref{muc}, at which the boson star solution emerges. In particular, we will show that the quadratic coefficient $K$ vanishes at $\mu=\mu_c$, implying that the grand potential $\Omega(\epsilon_*;\mu)=K(\mu,\rho_1)^2/(4B)$ approaches zero quadratically as $\mu\to\mu_c$. 

Finally we note that the sign of the grand potential is determined by the quartic coefficient $B$. For $B<0$, the condensate lowers the grand potential relative to the AdS vacuum, and the stationary configuration corresponds to a local minimum with respect to variations of $\epsilon$. Conversely, for $B>0$, the grand potential is higher than that of the AdS vacuum, and the stationary configuration corresponds to a local maximum.

\subsection{Boson star as grand-canonical instability}\label{ref:staraction}

We now study in detail the $O(\epsilon^2)$ action $K(\mu,\rho_1)$ close to the critical point $\mu=\mu_c$. As mentioned in the previous section, the profile $\rho_1(r)$ is required to be regular at $r=0$ and normalizable at the AdS boundary. We keep the chemical potential arbitrary in order to study $K(\mu,\rho_1)$ as a function of the boundary source and study its behavior at the critical value $\mu_c$. 
Let's remind the expression for the quadratic action $K(\mu,\rho_1)$, derived in previous section,
\begin{equation}
\begin{split}
&K(\mu,\rho_1)=-\int_0^\infty dr\,r^2\left[\left(1+\frac{r^2}{L^2}\right)(\rho_1')^2+m_{\mathrm{eff}}^2(r)\rho_1^2\right]\,,\\
&m_{\mathrm{eff}}^2(r)=m^2-\frac{q^2\mu^2}{1+\frac{r^2}{L^2}}\,.
\label{effectiveScalarMass}
\end{split}
\end{equation}
First, we note that the effect of the chemical potential is to lower the effective mass of the charged scalar in the interior of the bulk, while its contribution vanishes at the AdS boundary. This is a typical behavior in charged solutions with scalar hair (see, for example, \cite{Gubser:2008px}). We stress that a negative effective mass in some radial region is not sufficient to produce a condensate. Indeed, in the present model, the bare scalar mass is already negative in the AdS vacuum, $m^2=-2L^{-2}$, while remaining above the BF bound. The crucial condition for the formation of a condensate is that the negative contribution from the effective mass must be sufficiently large to overcome the positive contribution from the radial gradient of $\rho_1$, represented by the kinetic term $(\rho_1')^2$ in \eqref{effectiveScalarMass}. This balance is measured by the coefficient $K(\mu,\rho_1)$.

We now evaluate $K(\mu,\rho_1)$ at the critical value $\mu=\mu_c$ and show that
\begin{equation}
K(\mu_c,\rho_1)=0.
\end{equation}
Varying $K(\mu,\rho_1)$ with respect to $\rho_1$ gives the linearized scalar equation \eqref{eqrho1}, which we recall here:
\begin{equation}
\partial_r\left[r^2\left(1+\frac{r^2}{L^2}\right)\rho_1'\right]-r^2\left(m^2-\frac{q^2\mu^2}{1+r^2/L^2}\right)\rho_1=0.
\label{KscalarEOM}
\end{equation}
As shown in the previous section, for $m^2=-2/L^2$, a regular and normalizable solution exists at $\mu_c=2/(qL)$ and is given by $\rho_1(r)=1/(1+r^2/L^2)$.

Integrating the radial kinetic term by parts and using the equation of motion for $\rho_1$, the bulk contributions to $K(\mu_c,\rho_1)$ cancel. The remaining boundary contribution is
\begin{equation}
K(\mu_c,\rho_1)=-\left[r^2\left(1+\frac{r^2}{L^2}\right)\rho_1\rho_1'\right]_{0}^{\infty}.
\label{eq:KboundaryTerm}
\end{equation}
At the center, regularity implies $\rho_1(r)=1+O(r^2)$ and $\rho_1'(r)=O(r)$. At the AdS boundary, normalizability implies $\rho_1(r)=O(r^{-2})$ and $\rho_1'(r)=O(r^{-3})$. The boundary contribution therefore vanishes at both ends, giving $K(\mu_c,\rho_1)=0$. 

Let's now study how $K$ changes when the chemical potential moves away from the critical point. In this calculation, $\rho_1$ is kept fixed at its critical profile $\rho_1(r)=1/(1+r^2/L^2)$. Since the radial kinetic term and the bare mass term do not depend on $\mu$, they are identical in $K(\mu,\rho_1)$ and $K(\mu_c,\rho_1)$ and cancel in their difference. We therefore obtain
\begin{equation}
K(\mu,\rho_1)-K(\mu_c,\rho_1)
=
q^2\left(\mu^2-\mu_c^2\right)
\int_0^\infty dr\,
\frac{r^2\rho_1^2}{1+r^2/L^2}.
\label{eq:Kdifference}
\end{equation}
Using $K(\mu_c,\rho_1)=0$ and the critical profile $\rho_1(r)=1/(1+r^2/L^2)$, this gives
\begin{equation}
K(\mu,\rho_1)
=
q^2\left(\mu^2-\mu_c^2\right)
\int_0^\infty dr\,
\frac{r^2}{\left(1+r^2/L^2\right)^3}
=
\frac{\pi q^2L^3}{16}
\left(\mu^2-\mu_c^2\right).
\label{eq:KexactMu}
\end{equation}
Thus, for the critical profile $\rho_1$, the dependence of $K$ on the chemical potential is exactly quadratic.
Finally, writing $\mu^2-\mu_c^2=2\mu_c(\mu-\mu_c)+(\mu-\mu_c)^2$
and using $\mu_c=2/(qL)$, we obtain
\begin{equation}
K(\mu,\rho_1)
=
\frac{\pi qL^2}{4}\left(\mu-\mu_c\right)
+
\frac{\pi q^2L^3}{16}\left(\mu-\mu_c\right)^2.
\label{KexplicitMu}
\end{equation}
Equation \eqref{KexplicitMu} shows that $K$ becomes positive for $\mu>\mu_c$, sufficiently close to the critical point. Since the quadratic contribution to the grand potential is $-\epsilon^2 K(\mu,\rho_1)$, a small scalar condensate lowers the grand potential relative to the AdS vacuum at fixed $\mu$. The AdS vacuum therefore ceases to be a local minimum of the grand potential along the scalar zero-mode direction.

We stress that this instability is relevant in the grand-canonical ensemble and does not necessarily imply a dynamical instability. Indeed, the Lorentzian normal frequencies of scalar perturbations around the AdS vacuum satisfy $(\omega+q\mu)^2=E_{p,\ell}^2$ and remain real, so these linearized perturbations do not exhibit exponential growth. Whether the condensate corresponds to a locally stable configuration depends on the $O(\epsilon^4)$ effective action, which we examine in the following subsection.

Finally, we observe that the first derivative of $K$ has also a natural interpretation in terms of the star charge. The charge parameter of the boson star has the expansion \eqref{StarPar},
\begin{equation}
Q
=
\frac{\pi qL^2}{4}\epsilon^2
+
O(\epsilon^4)
=
\left.
\frac{\partial K(\mu,\rho_1)}{\partial\mu}
\right|_{\mu=\mu_c}
\epsilon^2
+
O(\epsilon^4).
\label{eq:chargeExpansionK}
\end{equation}
Thus, the same derivative that controls how $K$ departs from zero across the critical point also reproduces, at leading order, the charge carried by the boson star.

\subsection{Convexity and the binding energy}

We now move to the $O(\epsilon^4)$ contribution to the boson star action. In particular, we want to determine the coefficient $B$ introduced in \eqref{actionExpansion}. To this aim we compute the grand-canonical potential of the boson star directly from the asymptotic quantities $M$, $\mu$, and $Q$ given in \eqref{StarPar}, and expand it up to $O(\epsilon^4)$. We then compare this result with the grand-canonical potential obtained from the action expansion, where the $O(\epsilon^2)$ term $K(\mu,\rho_1)$ is already known from the previous section. Matching the two expressions at $O(\epsilon^4)$ allows us to determine $B$.



We now evaluate the grand-canonical potential of the boson star using the asymptotic quantities introduced in \eqref{StarPar}. We obtain
\begin{equation}
\begin{split}
\Omega ={}& M\kappa^{-2}-\mu Q
=\left(\frac{\pi L}{2}-\mu_c\frac{\pi qL^2}{4}\right)\epsilon^2 \\
&+\left[M_4\kappa^{-2}-\mu_cQ_4
-\left(\frac{5qL}{8}-\frac{\kappa^2}{2qL}+\frac{\lambda L}{4q}\right)
\frac{\pi qL^2}{4}\right]\epsilon^4+O(\epsilon^6).
\end{split}
\label{GrandPotentialExpansion}
\end{equation}
Notice that $\mu_4$ does not contribute at this order, since it multiplies the leading charge, which is already of order $\epsilon^2$. Using the critical chemical potential $\mu_c=2/(qL)$, the coefficient of $\epsilon^2$ in \eqref{GrandPotentialExpansion} vanishes identically.
We are left with the quartic contribution. Using the coefficients $M_4$ and $Q_4$ given in \eqref{4orderQ}, the coefficient of $\epsilon^4$ reduces to
\begin{equation}
\Omega=-\frac{\pi L^3}{64}\left(5q^2-\frac{4\kappa^2}{L^2}+2\lambda\right)\epsilon^4
+O(\epsilon^6).
\label{GrandPotentialquartic}
\end{equation}

Let's compare this result with the reduced action at fixed boundary chemical potential. From \eqref{actionExpansion}, the grand-canonical functional, before imposing stationarity in $\epsilon$ and with the vacuum contribution subtracted, has the expansion
\begin{equation}
\Omega=-K(\mu,\rho_1)\epsilon^2-B\epsilon^4+O(\epsilon^6).
\label{GrandPotentialFromAction}
\end{equation}
Importantly, the first term in \eqref{GrandPotentialFromAction} itself contributes at order $\epsilon^4$, because $\mu-\mu_c=O(\epsilon^2)$. This contribution can be evaluated directly using the expression for $K(\mu,\rho_1)$ obtained in \eqref{eq:KexactMu}. Substituting the chemical potential of the star given in \eqref{StarPar}, we obtain
\begin{equation}
K(\mu,\rho_1)=\frac{\pi L^3}{32}\left(5q^2-\frac{4\kappa^2}{L^2}+2\lambda\right)\epsilon^2
+O(\epsilon^4).
\label{Kquartic}
\end{equation}
Consequently, the quadratic term of the action contributes to \eqref{GrandPotentialFromAction} at precisely the same perturbative order as the coefficient $B$.

We can now evaluate \eqref{GrandPotentialFromAction} on the boson star solution, with $K$ given by \eqref{Kquartic}, and compare it with the independent result for $\Omega$ in \eqref{GrandPotentialquartic}. For consistency, the coefficients at $O(\epsilon^4)$ must agree, namely
\begin{equation}
-\frac{\pi L^3}{64}\left(5q^2-\frac{4\kappa^2}{L^2}+2\lambda\right)
=-\frac{\pi L^3}{32}\left(5q^2-\frac{4\kappa^2}{L^2}+2\lambda\right)-B.
\label{BMatching}
\end{equation}
We therefore obtain
\begin{equation}
B=-\frac{\pi L^3}{64}\left(5q^2-\frac{4\kappa^2}{L^2}+2\lambda\right).
\label{B}
\end{equation}
We can make some comments on this result.
First, formula \eqref{B} can be checked directly by expanding the renormalized action \eqref{actionExpansion} at fixed chemical potential. Inserting the $O(\epsilon^2)$ profiles $f_2(r)$, $h_2(r)$, and $\psi_2(r)$ from \eqref{psi2sol}, together with the leading scalar profile $\rho_1(r)$, and including the gravitational boundary terms and counterterms discussed in \ref{ref:staraction}, gives
\begin{equation}
B=B_A+B_g+B_\lambda,
\label{BDecomposition}
\end{equation}
where
\begin{equation}
\begin{aligned}
B_A&=-\frac12\int_0^\infty dr\,r^2(\psi_2')^2
=-\frac{5\pi q^2L^3}{64},\\[5pt]
B_g&=-\frac{1}{2\kappa^2}\int_0^\infty dr\,
\left[\frac{f_2}{1+r^2/L^2}+\left(1+\frac{r^2}{L^2}\right)h_2\right]
\partial_r\left[r\left(1+\frac{r^2}{L^2}\right)^2h_2\right]
=\frac{\pi\kappa^2L}{16},\\[5pt]
B_\lambda&=-\lambda\int_0^\infty dr\,r^2\rho_1^4
=-\frac{\pi\lambda L^3}{32}\,.
\end{aligned}
\label{QuarticContributionB}
\end{equation}
The sum of the three contributions in \eqref{QuarticContributionB} reproduces \eqref{B}.

The second comment on formula \eqref{B} concerns its sign, which determines the local stability of the condensate under variations of its amplitude. Using the stationarity condition derived in \eqref{OmegaMincmq}, the second derivative of the grand-canonical potential \eqref{StarGranCanPot}, evaluated on the boson star solution at fixed chemical potential, is
\begin{equation}
\left.\frac{\partial^2\Omega}{\partial\epsilon^2}\right|_{\epsilon=\epsilon_*,\,\mu}
=-8B\epsilon_*^2+O(\epsilon_*^4).
\label{AmplitudeCurvature}
\end{equation}
The condition $B<0$ is equivalent to $5q^2-\frac{4\kappa^2}{L^2}+2\lambda>0$ and implies that the boson star is a local minimum with respect to homogeneous amplitude variations. Moreover, its grand-canonical potential satisfies $\Omega=B\epsilon_*^4+O(\epsilon_*^6)<0$, so it is thermodynamically favored over the AdS vacuum at the same chemical potential. 
For $B>0$, the stationary configuration is instead a local maximum in the amplitude direction. At $B=0$, the quartic approximation is insufficient to determine the local stability of the condensate.

Finally, we discuss to the physical interpretation of the quartic coefficient $B$ in terms of the self-binding energy of charged particles in AdS. As we mentioned in the Introduction, the self-binding energy $\gamma$ measures the leading interaction energy between two charged scalar particles occupying the lowest-energy mode of global AdS. It receives contributions from electromagnetic and gravitational interactions, as well as from the scalar self-interaction. Building on \cite{Fitzpatrick:2011dm}, the self-binding energy was computed perturbatively in \cite{Andriolo:2022hax} for the model considered here, defined in \eqref{mainaction}. We will now show that the coefficient $B$, obtained from the boson star solution, reproduces this two-particle interaction energy. To establish this relation, we must account for the normalization of the scalar mode used in the two-particle calculation of \cite{Andriolo:2022hax}. In that calculation, the lowest-energy scalar mode is normalized as $\psi_0=(\pi L)^{-1}e^{-2it/L}\rho_1(r)$ for $\Delta=2$. In our boson star construction, instead, the radial profile is normalized by $\rho_1(0)=1$, with its overall amplitude controlled by $\epsilon$. 

As discussed at the beginning of this section, the boson star can be interpreted semiclassically as a condensate in which the lowest-energy scalar mode of AdS is macroscopically occupied. In this picture, the classical scalar field represents the mean field of a state with a large occupation number $n$. The backreaction of the star encodes the interactions among its constituent particles. Since each scalar quantum carries charge $q$, the total occupation number is
\begin{equation}
n=\frac{4\pi Q}{q}=\pi^2L^2\epsilon^2+O(\epsilon^4)\,,
\label{OccupationNumber}
\end{equation}
where we used the charge of the star $Q$ given in \eqref{StarPar}.

We can now relate the energy of the boson star to the interactions among its constituents. The energy--charge relation has already been derived in \eqref{eq:BSEnergyCharge}. Using \eqref{OccupationNumber} to express the charge in terms of the occupation number, we obtain
\begin{equation}
4\pi E(Q)=\frac{2n}{L}
+\frac{1}{16\pi^2L}
\left(5q^2-\frac{4\kappa^2}{L^2}+2\lambda\right)n^2+\cdots.
\label{eq:BSCoherentEnergy}
\end{equation}
The first term is the energy of $n$ non-interacting scalar particles occupying the lowest-energy mode of global AdS, whose single-particle energy is $2/L$. The quadratic term gives the leading contribution from interactions among these particles.

To interpret this contribution, we consider the quantization of the lowest-energy scalar mode in global AdS. We denote by $a^\dagger$ and $a$ the corresponding creation and annihilation operators and by $E_n$ the energy of the state $|n\rangle$ containing $n$ scalar particles in this mode. The self-binding energy $\gamma$ measures the interaction energy of two particles relative to the sum of their individual energies, namely $\gamma=E_2-2E_1$. At leading order, the effective two-body interaction Hamiltonian and the corresponding energy shift are given by
\begin{equation}
H_{\mathrm{int}}=\frac{\gamma}{2}a^{\dagger 2}a^2,\qquad
E_n-nE_1=\frac{\gamma}{2}n(n-1)+\cdots.
\label{NumberStateInteraction}
\end{equation}
The factor $n(n-1)/2$ follows from the action of the operator $a^{\dagger 2}a^2$ on the number state $|n\rangle$ and counts the number of distinct interacting pairs. In the classical limit of large occupation number, the leading interaction contribution to the energy is $\gamma n^2/2$. Consequently, the leading interaction contribution to the classical energy is $\gamma n^2/2$.

We can therefore identify the self-binding energy by comparing the coefficient of $n^2$ in \eqref{eq:BSCoherentEnergy} with $\gamma/2$. This gives
\begin{equation}
\gamma=\frac{1}{8\pi^2L}\left(5q^2-\frac{4\kappa^2}{L^2}+2\lambda\right).
\label{BindingEnergy}
\end{equation}
Comparing this result with the quartic coefficient $B$ obtained in \eqref{B}, we find
\begin{equation}
\gamma=-\frac{8}{\pi^3L^4}B.
\label{BindingEnergyFromB}
\end{equation}
Our result for the self-binding energy $\gamma$ exactly reproduces the $\mathrm{AdS}_4$ result for $\Delta=2$ reported in Table 1 of \cite{Andriolo:2022hax}, upon identifying their quartic coupling $a$ with our $\lambda$ and their gauge coupling-charge product $g_1q_1$ with our $q$, and setting $b=c=Y=\delta=0$ in their conventions. The non-negative self-binding condition is therefore equivalent, at the order considered, to
\begin{equation}
\gamma\geq0\quad\Longleftrightarrow\quad B\leq0
\quad\Longleftrightarrow\quad
5q^2-\frac{4\kappa^2}{L^2}+2\lambda\geq0.
\label{LocalWGCCondition}
\end{equation}
Furthermore, taking the second derivative of the energy--charge relation \eqref{eq:BSEnergyCharge} and using \eqref{BindingEnergy}, we obtain
\begin{equation}
\frac{d^2E}{dQ^2}=\frac{4\pi}{q^2}\gamma+O(Q).
\label{ConvexityBindingEnergy}
\end{equation}
Thus, positive self-binding energy implies local convexity of the boson star energy at small charge. This agrees with the stability criterion obtained from the curvature of the grand-canonical potential in \eqref{AmplitudeCurvature}. At $\gamma=0$, the leading curvature vanishes and higher-order terms are needed to determine its sign.

It is interesting to compare these results with the analysis of \cite{Ishii:2024pnh}. For $\lambda=0$, our convexity condition agrees with their result for $d=3$ and $\Delta=2$, namely $q^2L^2>4\kappa^2/5$. However, comparing the energies of the boson star and small extremal Reissner--Nordstr\"om--AdS black holes at the same charge gives the stronger condition $q^2L^2>2\kappa^2$. Therefore, in the interval $4\kappa^2/5<q^2L^2<2\kappa^2$, the boson star has a locally convex energy--charge relation but is not energetically favored over the corresponding extremal black holes. As discussed in \cite{Ishii:2024pnh}, hairy black holes also play an important role in the thermodynamic phase structure and the restoration of convexity across different branches.

This comparison illustrates the distinction between positive self-binding energy, local thermodynamic stability, and global energetic preference. Our perturbative analysis establishes the convexity of the small-charge boson stars, but does not determine its stability under arbitrary bulk perturbations or its dominance over all competing gravitational configurations. In particular, positive self-binding energy should not be identified with a black hole discharge criterion. Moreover, the positive-binding formulation of the WGC in AdS \cite{Aharony:2021mpc} requires the existence of at least one suitable charged species, rather than imposing this condition on every charged scalar in the theory.

\section{The holographic Goldstone}
\label{sec:holographicGoldstone}

In this section, we investigate the holographic description of the boson star.
Holographically, the boson star corresponds to a charged state of the CFT defined on the boundary $\mathbb{R}_t\times S^2$. The normalizable scalar profile implies that a charged scalar operator acquires a non-vanishing expectation value, signaling spontaneous breaking of the global $U(1)$ symmetry. We are therefore interested in the low-energy dynamics of this spontaneously broken phase. In particular, the goal of this section is to determine whether a Goldstone effective theory emerges holographically and to derive its action directly from the bulk fluctuations.

Since the spatial manifold is compact, the validity of a Goldstone description requires some care. Such a description can be meaningful when the curvature scale of $S^2$ is parametrically small compared with the scale controlling the Goldstone dynamics. This corresponds to the large-$f$ regime discussed in \cite{Orlando:2023ljh}, where $f$ denotes the Goldstone decay constant. For a CFT in $d$ spacetime dimensions, $f$ has mass dimension $[f]=(d-2)/2$, so the relevant dimensionless parameter on a sphere of radius $L$ is $fL^{(d-2)/2}$. The large-$f$ regime is therefore characterized by $fL^{(d-2)/2}\gg1$. In our case, with $d=3$, this condition becomes
\begin{equation}\label{largef}
f\sqrt{L}\gg1\,.
\end{equation}
We will analyize in detail this aspect in Subsection \ref{sec:GoldstoneValidity}.

Deriving the corresponding three-dimensional Goldstone action directly from the bulk theory is highly non-trivial. To address this problem, we follow the approach of \cite{Esposito:2016ria}, adapting it to the boson star in global AdS. We first introduce scalar and gauge fluctuations around the boson star solution and derive their quadratic bulk action, keeping the metric fixed. In the low-energy regime, the fluctuation equations allow us to reduce the action to radial boundary terms. This procedure yields the three-dimensional two-derivative action for the Goldstone mode.

Our main result is showing that the propagation of the Goldstone mode is directly related to the self-binding energy of the boson star constituents. In the perturbative regime, we find
\begin{equation}
c_s^2=\frac{2\pi L}{q}\,\gamma\,Q+O(Q^2)\,,
\label{SoundSpeedBindingRelation}
\end{equation}
where $\gamma$ is the self-binding energy introduced in \eqref{BindingEnergy}. Thus, the sign of the leading contribution to $c_s^2$ is determined by the sign of the self-binding energy.

The section is organized as follows. We first introduce the scalar and gauge fluctuations around the boson star background and derive their quadratic action. We then solve the fluctuation equations in the low-energy regime and show how the on-shell action reduces to radial boundary terms. Finally, we extract the three-dimensional Goldstone effective action and establish the relation between its propagation speed and the self-binding energy.

\subsection{Boson stars as holographic superfluid}
\label{sec:holodictionary}

To interpret the boson star as a holographic condensate, we first need to identify the boundary quantities associated with the bulk fields. In particular, the electrostatic potential and its asymptotic behavior determine the chemical potential and charge density of the dual CFT. Together with the scalar condensate, these quantities characterize the charged state described by the boson star.

The conserved current $J_\mu$ associated with the global $U(1)$ symmetry is dual to the bulk gauge field $A_\mu$. The asymptotic expansion of the electrostatic potential in \eqref{starSolAsym} takes the form
\begin{equation}
\psi(r)=\mu-\frac{Q}{r}+\cdots.
\end{equation}
According to the holographic dictionary, the boundary value $\mu=\lim_{r\rightarrow\infty}\psi(r)$ acts as a source for the charge density and is identified with the chemical potential. The subleading coefficient $Q$, on the other hand, determines the expectation value of the conserved current. In our conventions, the charge density is $\langle J^t\rangle=Q/L^2$, where\footnote{We normalize the conserved charge as $Q\equiv (4\pi)^{-1}\int_{S^2}L^2\,d\Omega_2\,\langle J^t\rangle$. For the spherically symmetric configurations considered here, this gives $\langle J^t\rangle=Q/L^2$.}
\begin{equation}
Q=\lim_{r\rightarrow\infty}r^2\partial_r\psi(r).
\end{equation}

Although a constant bulk potential $A_t=\mu$ is locally pure gauge, its boundary value is physical in the holographic setup, since it specifies the chemical potential of the boundary theory. Gauge transformations on the bulk, shifting this boundary value, change the boundary conditions and hence the thermodynamic setup. In particular, even when the bulk field strength vanishes, a nonzero boundary value of $A_t$ can affect the energies of charged states through their coupling to the chemical potential.

The expectation value of the scalar operator provides an order parameter for the condensed phase. For $m^2L^2=-2$, in the standard quantization, the coefficient of the $r^{-1}$ term corresponds to the source of the dual scalar operator, while the coefficient of the $r^{-2}$ term determines its expectation value. For the boson star solution in \eqref{starSolAsym},
\begin{equation}
\rho(r)=\frac{\epsilon L^2}{r^2}+\cdots,
\end{equation}
and hence
\begin{equation}
\langle\mathcal{O}\rangle
=
\frac{1}{L}
\lim_{r\rightarrow\infty}
\frac{r^2}{L^2}\rho(r)
=
\frac{\epsilon}{L}.
\end{equation}
As discussed above, the vanishing of the $r^{-1}$ coefficient corresponds to a source-free boundary condition. This ensures that the global $U(1)$ symmetry of the dual CFT is not explicitly broken by the scalar source, allowing us to interpret the condensate as spontaneous symmetry breaking in the semiclassical limit.

\subsection{The boson star fluctuations}
\label{sec:Fluctuations}

Let us start from the general boson star Ansatz introduced in Subsection~\ref{sec:bosonstarsolution}, whose static form is given in \eqref{BosonStarAnsatz} and whose $\epsilon$-expansion is given in \eqref{pertAnsaz}. We consider fluctuations of the gauge field and of the scalar. For the scalar we introduce
\begin{equation}
\Phi=\left(\rho(r;\epsilon)+\delta\rho(r,x)\right)e^{-iq\pi(r,x)}\,,
\label{PhiFluctuation}
\end{equation}
and for the gauge field
\begin{equation}
A_t=\psi(r;\epsilon)+\delta A_t(r,x),
\label{GaugeFluctuationt}
\end{equation}
\begin{equation}
A_r=\delta A_r(r,x),\qquad
A_i=\delta A_i(r,x),
\label{GaugeFluctuationtir}
\end{equation}
with $x=(t,\theta,\phi)$. In \eqref{PhiFluctuation} and \eqref{GaugeFluctuationt}, the dependence of the background fields $\rho$ and $\psi$ on the perturbative parameter $\epsilon$ is made explicit. These are the boson star solutions introduced in \eqref{pertAnsaz}. The scalar covariant derivative takes the form
\begin{equation}
D_\mu\Phi=e^{-iq\pi}\left[
\partial_\mu(\rho+\delta\rho)
-iq(\rho+\delta\rho)
\left(\psi(r;\epsilon)\delta_\mu^t+\delta A_\mu+\partial_\mu\pi\right)
\right].
\label{ScalarCovariantDerivative}
\end{equation}
The phase therefore enters only through the gauge-invariant combination $\delta A_\mu+\partial_\mu\pi$.
We treat the metric as a fixed background metric of the form
\begin{equation}
ds^2=-f(r)\,dt^2+h(r)\,dr^2+r^2\gamma_{ij}dx^i dx^j,
\label{GoldstoneMetric}
\end{equation}
where $\gamma_{ij}$ denotes the metric on the unit $S^2$. For the moment, we will hold the metric fixed and expand the scalar-Maxwell action. The role of metric fluctuations will be discussed below, when we will specialize
to fluctuations associated with variations along the boson star solutions.

Expanding the scalar-Maxwell part of the action \eqref{model} to second order in the fluctuations gives
\begin{equation}
\begin{split}
 S_{\rm fluct}^{(2)}&=-\int d^4x\sqrt{-g}\Bigg[
 g^{\mu\nu}\partial_\mu\delta\rho\,\partial_\nu\delta\rho
 +\left(m^2+6\lambda\rho^2-\frac{q^2\psi^2}{f}\right)(\delta\rho)^2
 \\
 &+q^2\rho^2g^{\mu\nu}
 \left(\delta A_\mu+\partial_\mu\pi\right)
 \left(\delta A_\nu+\partial_\nu\pi\right)
 -\frac{4q^2\rho\psi}{f}\,\delta\rho\left(\delta A_t+\dot\pi\right)
 +\frac14\delta F_{\mu\nu}\delta F^{\mu\nu}
 \Bigg],
\end{split}
\label{FluctQuadraticAction}
\end{equation}
with $\delta F_{\mu\nu}=\partial_\mu\delta A_\nu-\partial_\nu\delta A_\mu$.
Varying \eqref{FluctQuadraticAction} with respect to $\delta\rho$ and $\delta A_\mu$ gives
\begin{equation}
\begin{split}
&\nabla^2\delta\rho
-\left(
m^2+6\lambda\rho^2-\frac{q^2\psi^2}{f}
\right)\delta\rho
+\frac{2q^2\rho\psi}{f}
\left(\delta A_t+\dot\pi\right)=0,\\
&\nabla_\mu\delta F^{\mu\nu}
-2q^2\rho^2
\left(\delta A^\nu+\partial^\nu\pi\right)
+\frac{4q^2\rho\psi}{f}\,
\delta\rho\,\delta^\nu_t=0\,.
\end{split}
\label{EOMfluct}
\end{equation}
Here and in the following, the prime and the dot denote radial and time derivatives respectively.

Since we are interested in the low energy regime of the boundary theory, we organize the fluctuation equations in an expansion in derivatives along the boundary directions. Following~\cite{deBoer:2015ija,Esposito:2016ria}, we introduce a formal parameter $\varepsilon_{\partial}$ and take
$\partial_t,\partial_i\sim O(\varepsilon_{\partial})$, while $\partial_r\sim O(1)$. Thus, the low energy expansion refers only to the dependence of the fluctuations on the boundary coordinates, whereas their radial profiles are kept fully unrestricted. The fluctuations are assigned the scalings
$\delta\rho,\delta A_t,\delta A_i\sim O(1)$ and
$\pi,\delta A_r\sim O(\varepsilon_{\partial}^{-1})$.
We point out that these assignments are not arbitrary, but are chosen so that the fluctuation equations admit a consistent expansion order by order in $\varepsilon_{\partial}$. Since each boundary derivative carries one power of $\varepsilon_{\partial}$, the scaling $\pi\sim O(\varepsilon_{\partial}^{-1})$ implies
$\dot\pi,\partial_i\pi\sim O(1)$. Formally, each fluctuation equation can be organized as
$\mathcal{E}=\mathcal{E}^{(0)}+\varepsilon_{\partial}\mathcal{E}^{(1)}+\varepsilon_{\partial}^2\mathcal{E}^{(2)}+\cdots=0$, with the equation at each order required to vanish separately.

Applying this power counting to \eqref{EOMfluct}, the radial component of the Maxwell equation gives, at leading order,
\begin{equation}
\delta A_r+\pi'=0.
\label{RadialConstraintFluct}
\end{equation}
The remaining equations depend on the combinations $\delta A_t+\dot\pi$ and $\delta A_i+\partial_i\pi$. They take the form
\begin{equation}
\begin{split}
&\frac{1}{r^2\sqrt{fh}}
\partial_r\left(
r^2\sqrt{\frac{f}{h}}\,\delta\rho'
\right)
-\left(
m^2+6\lambda\rho^2-\frac{q^2\psi^2}{f}
\right)\delta\rho
+\frac{2q^2\rho\psi}{f}
\left(\delta A_t+\dot\pi\right)=0,
\\
&\partial_r\left(
\frac{r^2}{\sqrt{fh}}
\left(\delta A_t+\dot\pi\right)'
\right)
-2q^2r^2\sqrt{\frac{h}{f}}\,
\rho^2\left(\delta A_t+\dot\pi\right)
-4q^2r^2\sqrt{\frac{h}{f}}\,
\rho\psi\,\delta\rho=0,
\\
&\partial_r\left(
\sqrt{\frac{f}{h}}
\left(\delta A_i+\partial_i\pi\right)'
\right)
-2q^2\sqrt{fh}\,
\rho^2\left(\delta A_i+\partial_i\pi\right)=0.
\end{split}
\label{EOMfluctEpsilon}
\end{equation}
We will use these equations to reduce the quadratic action to radial boundary terms. The explicit fluctuation profiles will only be needed when evaluating the contribution at the AdS boundary.

\subsection{The Goldstone action}
\label{sec:GolstoneAction}

We now rewrite the quadratic action \eqref{FluctQuadraticAction} in a partially on-shell form. Using the low energy scalings introduced at the beginning of Subsection~\ref{sec:Fluctuations} and the radial constraint \eqref{RadialConstraintFluct}, we obtain
\begin{equation}
\begin{split}
 S_{\rm fluct}^{(2)}=&\int dt\,dr\,d\Omega_2\Bigg[
 -r^2\sqrt{\frac{f}{h}}(\delta\rho')^2
 -r^2\sqrt{fh}\left(
 m^2+6\lambda\rho^2-\frac{q^2\psi^2}{f}
 \right)(\delta\rho)^2
 \\
 &+q^2r^2\sqrt{\frac{h}{f}}\rho^2\left(\delta A_t+\dot\pi\right)^2
 +4q^2r^2\sqrt{\frac{h}{f}}\rho\psi\,\delta\rho\left(\delta A_t+\dot\pi\right)
 +\frac{r^2}{2\sqrt{fh}}\left[\left(\delta A_t+\dot\pi\right)'\right]^2
 \\
 &-q^2\sqrt{fh}\rho^2\gamma^{ij}
 \left(\delta A_i+\partial_i\pi\right)
 \left(\delta A_j+\partial_j\pi\right)
 -\frac12\sqrt{\frac{f}{h}}\gamma^{ij}
 \left(\delta A_i+\partial_i\pi\right)'
 \left(\delta A_j+\partial_j\pi\right)'
 \Bigg].
\end{split}
\label{ReducedQuadraticAction}
\end{equation}

Let us first consider the temporal contribution. Using the first equation in \eqref{EOMfluctEpsilon} to simplify the terms involving $\delta\rho$, we find
\begin{equation}
\begin{split}
 S_{t,\rm fluct}^{(2)}
 =\int dt\,dr\,d\Omega_2\Bigg[&
 -\partial_r\left(
r^2\sqrt{\frac{f}{h}}\,\delta\rho\,\delta\rho'
\right)
+q^2r^2\sqrt{\frac{h}{f}}\rho^2\left(\delta A_t+\dot\pi\right)^2
 \\
 &+2q^2r^2\sqrt{\frac{h}{f}}\rho\psi\,\delta\rho
 \left(\delta A_t+\dot\pi\right)
 +\frac{r^2}{2\sqrt{fh}}
 \left[\left(\delta A_t+\dot\pi\right)'\right]^2
 \Bigg].
\end{split}
\label{TemporalBoundaryActionTMP}
\end{equation}

Using the second equation in \eqref{EOMfluctEpsilon}, the remaining bulk terms combine into a second radial derivative. The temporal action therefore becomes
\begin{equation}
S_{t,\rm fluct}^{(2)}
=
\int dt\,d\Omega_2
\left[
-r^2\sqrt{\frac{f}{h}}\,\delta\rho\,\delta\rho'
+\frac{r^2}{2\sqrt{fh}}
\left(\delta A_t+\dot\pi\right)
\left(\delta A_t+\dot\pi\right)'
\right]_{r=0}^{r=\infty}.
\label{TemporalBoundaryAction}
\end{equation}

We first evaluate the lower boundary. The behavior of the boson star at the center is given in \eqref{starSolCore}. In particular, $f$, $h$, $\rho$ and $\psi$ are finite at $r=0$. We assume that the fluctuations are also regular in $r=0$. Since both terms in \eqref{TemporalBoundaryAction} contain an explicit factor $r^2$, the temporal contribution at $r=0$ vanishes.

We now evaluate the upper boundary. The asymptotic form of the boson star is given in \eqref{starSolAsym}. In particular, as $r\rightarrow\infty$ the metric functions satisfy
\begin{equation}
f\simeq h^{-1}\simeq\frac{r^2}{L^2}.
\label{AsymptoticMetric}
\end{equation}

In this limit, the radial metric has the same leading asymptotic form as AdS in Poincar\'e coordinates, while the corrections associated with the curvature of the $S^2$ are subleading. Using \eqref{AsymptoticMetric} in \eqref{EOMfluctEpsilon}, the fluctuation equations therefore take the same asymptotic form as in~\cite{Esposito:2016ria}, namely
\begin{equation}
\begin{split}
&\frac{1}{L^2r^2}\partial_r(r^4\delta\rho')
-\left(
m^2+6\lambda\rho^2-\frac{q^2L^2}{r^2}\psi^2
\right)\delta\rho
+\frac{2q^2L^2}{r^2}\rho\psi
\left(\delta A_t+\dot\pi\right)=0,
\\
&\partial_r\left[
r^2\left(\delta A_t+\dot\pi\right)'
\right]
-2q^2L^2\rho^2
\left(\delta A_t+\dot\pi\right)
-4q^2L^2\rho\psi\,\delta\rho=0,
\\
&\partial_r\left[
r^2\left(\delta A_i+\partial_i\pi\right)'
\right]
-2q^2L^2\rho^2
\left(\delta A_i+\partial_i\pi\right)=0.
\end{split}
\label{EOMfluctEpsilonAsymptotic}
\end{equation}

The background scalar equation \eqref{scalarEOMReal} and Maxwell equation \eqref{maxwellscalar} take, in the same asymptotic limit,
\begin{equation}
\begin{split}
&\frac{1}{L^2r^2}\partial_r(r^4\rho')
-\left(
m^2+2\lambda\rho^2-\frac{q^2L^2}{r^2}\psi^2
\right)\rho=0,
\\
&\partial_r(r^2\psi')
-2q^2L^2\rho^2\psi=0.
\end{split}
\label{BackgroundEOMAsymptotic}
\end{equation}

Following the approach of \cite{Esposito:2016ria}, we compare the first two equations in \eqref{EOMfluctEpsilonAsymptotic} with the background equations in \eqref{BackgroundEOMAsymptotic}. To this end, we recall that the boson star solutions are constructed perturbatively in the amplitude $\epsilon$, as shown in \eqref{pertAnsaz}. We can therefore specialize the fluctuations introduced above to infinitesimal variations along this family of solutions. In particular, we consider the following infinitesimal displacement
\begin{equation}
\epsilon\rightarrow\epsilon+\delta\epsilon\,.
\end{equation}
To linear order in $\delta\epsilon$, the corresponding changes of background fields are
\begin{equation}
\begin{split}
\rho(r;\epsilon+\delta\epsilon)-\rho(r;\epsilon)
&=\delta\epsilon\,\partial_\epsilon\rho
=\delta\epsilon(\rho_1+3\epsilon^2\rho_3+\cdots),\\
\psi(r;\epsilon+\delta\epsilon)-\psi(r;\epsilon)
&=\delta\epsilon\,\partial_\epsilon\psi
=\delta\epsilon(2\epsilon\psi_2+4\epsilon^3\psi_4+\cdots).
\end{split}
\label{BosonStarProfileVariation}
\end{equation}

Differentiating the first equation in \eqref{BackgroundEOMAsymptotic} with respect to $\epsilon$ reproduces the first equation in \eqref{EOMfluctEpsilonAsymptotic}, while differentiating the second equation in \eqref{BackgroundEOMAsymptotic} reproduces the second equation in \eqref{EOMfluctEpsilonAsymptotic}, provided we identify
\begin{equation}
\delta\rho
=\delta\epsilon\,\partial_\epsilon\rho,
\qquad
\delta A_t+\dot\pi
=\delta\epsilon\,\partial_\epsilon\psi.
\label{BosonStarFluctuations}
\end{equation}
In other words, these relations provide a particular solution of the asymptotic fluctuation equations and correspond to an infinitesimal displacement along the boson star solution.

To describe slowly varying fluctuations along the boundary directions, we promote the constant displacement to
\begin{equation}
\delta\epsilon\rightarrow\delta\epsilon(x).
\label{LocalEpsilonFluctuation}
\end{equation}
Because of the low energy scalings introduced in Subsection~\ref{sec:Fluctuations}, boundary derivatives of $\delta\epsilon(x)$ do not enter the radial equations at the retained order.

Importantly, we point out that, since $\epsilon$ parametrizes the fully-backreacted boson star solution through the Ansatz \eqref{pertAnsaz}, it is reasonable to assume that $\epsilon\rightarrow\epsilon+\delta\epsilon$ also induces variations of the metric. More explicitly, the metric functions are expected to vary as $f(r;\epsilon)\longrightarrow f(r;\epsilon+\delta\epsilon)$ and $h(r;\epsilon)\longrightarrow h(r;\epsilon+\delta\epsilon)$. This point requires some care because we derived the general action \eqref{FluctQuadraticAction} by keeping the metric fixed. We will return to this issue after deriving the temporal kinetic term.

Let's now introduce the boundary phase $\pi_B$. Choosing $\pi(0,x)=0$, we obtain \cite{Esposito:2016ria}
\begin{equation}
\pi(r,x)
=-\int_0^r ds\,\delta A_r(s,x)\,,
\qquad
\pi_B(x)
\equiv
\lim_{r\to\infty}\pi(r,x)
=-\int_0^\infty dr\,\delta A_r(r,x)\,,
\label{GoldstoneBoundaryPhase}
\end{equation}
where we used the radial constraint \eqref{RadialConstraintFluct}. We will identify $\pi_B$ with the boundary Goldstone field.

Given the assumption \eqref{LocalEpsilonFluctuation}, the variation $\delta\epsilon$ can be related to the temporal fluctuation at the AdS boundary. Along the boson star solution, the chemical potential depends on $\epsilon$ through \eqref{StarPar}. Therefore, under the displacement $\epsilon\rightarrow\epsilon+\delta\epsilon$, it varies as
\begin{equation}
\begin{split}
&\mu(\epsilon+\delta\epsilon)
=
\mu(\epsilon)
+
\frac{d\mu}{d\epsilon}\,\delta\epsilon
+
O(\delta\epsilon^2)\,,
\\
&\mu(\epsilon)
=
\mu_c
+
\left(
\frac{5qL}{8}
-\frac{\kappa^2}{2qL}
+\frac{\lambda L}{4q}
\right)\epsilon^2
+
O(\epsilon^4)\,.
\end{split}
\label{TemporalBoundaryCondition}
\end{equation}

At the AdS boundary, $\psi(\infty;\epsilon)=\mu(\epsilon)$ from \eqref{StarPar}, while the external temporal source is kept fixed, $\delta A_t(\infty,x)=0$. Since $\pi(\infty,x)=\pi_B(x)$ from \eqref{GoldstoneBoundaryPhase}, the boundary value of the gauge-invariant combination gives
$\dot\pi_B=(d\mu/d\epsilon)\delta\epsilon$. This relation can be inverted perturbatively,
\begin{equation}
\delta\epsilon
=\frac{d\epsilon}{d\mu}\,\dot\pi_B.
\label{BSdeltaEpsilon}
\end{equation}

Using \eqref{BSdeltaEpsilon} in the second relation of \eqref{BosonStarFluctuations}, the asymptotic temporal fluctuation can be written as
\begin{equation}
\delta A_t(r,x)+\dot\pi(r,x)
=\frac{d\epsilon}{d\mu}\,
\partial_\epsilon\psi(r;\epsilon)\,
\dot\pi_B(x).
\label{deltaAtTimeSolution}
\end{equation}
Together with the radial constraint \eqref{RadialConstraintFluct}, this gives
\begin{equation}
\delta F_{rt}
=\partial_r\delta A_t-\partial_t\delta A_r
=\frac{d\epsilon}{d\mu}\,
\partial_\epsilon\psi'\,
\dot\pi_B.
\label{Timedelta}
\end{equation}
The scalar fluctuation follows in the same way from the first relation in \eqref{BosonStarFluctuations},
\begin{equation}
\delta\rho(r,x)
=\frac{d\epsilon}{d\mu}\,
\partial_\epsilon\rho(r;\epsilon)\,
\dot\pi_B(x).
\label{deltarhoBS}
\end{equation}

We can now evaluate the upper boundary in the action \eqref{TemporalBoundaryAction}. From the normalizable scalar falloff in \eqref{starSolAsym}, one has $\delta\rho=O(r^{-2})$ and $\delta\rho'=O(r^{-3})$. Together with \eqref{AsymptoticMetric}, this makes the scalar boundary term vanish as $r^{-1}$. For the gauge contribution, we use \eqref{deltaAtTimeSolution} in the differentiated factor. The result is
\begin{equation}
\begin{split}
S_{t,\rm fluct}^{(2)}
&=\frac12\int dt\,d\Omega_2
\left[
\frac{r^2}{\sqrt{fh}}
\left(\delta A_t+\dot\pi\right)
\frac{d\epsilon}{d\mu}\,
\partial_\epsilon\psi'\,
\dot\pi_B
\right]_{r=\infty}
\\
&=\frac12\int dt\,d\Omega_2\,
\frac{dQ}{d\mu}\,\dot\pi_B^2.
\end{split}
\label{TemporalSurfaceAction}
\end{equation}
In the second line we used $\delta A_t(\infty,x)=0$, $fh\rightarrow1$ from \eqref{AsymptoticMetric}, and the definition $Q=\lim_{r\to\infty}r^2\psi'$ in \eqref{StarPar}, which implies $r^2\partial_\epsilon\psi'\rightarrow dQ/d\epsilon$.

We have derived \eqref{TemporalSurfaceAction} by keeping the metric fixed in the fluctuation action. We now verify that this approximation does not miss any contribution from metric fluctuations to the temporal kinetic term at the order considered. To this aim, we consider the complete variation of the action of the boson star, which also includes the induced variation of the metric.
We recall from \eqref{actionExpansion} that the on-shell action of the boson star can be expanded as
$S=S_{\rm vac}+\int dt\,d\Omega_2\left[K(\mu,\rho_1)\epsilon^2+B\epsilon^4+O(\epsilon^6)\right]$,
where $K$ is given in \eqref{Kfunctional} and $B$ in \eqref{B}. The metric corrections start at $O(\epsilon^2)$ in \eqref{pertAnsaz}, while their first non-trivial contribution to the on-shell action appears at $O(\epsilon^4)$ and is therefore included in $B$.

We now expand the action under $\epsilon\rightarrow\epsilon+\delta\epsilon$ and $\mu\rightarrow\mu+\dot{\pi}_B$. Here $\delta\epsilon$ and $\dot{\pi}_B$ are counted at the same order in fluctuations, consistently with \eqref{BSdeltaEpsilon}. The term linear in $\delta\epsilon$ vanishes upon using $K=-2B\epsilon^2+O(\epsilon^4)$, which follows from \eqref{Kquartic} and \eqref{B}, while the term linear in $\dot{\pi}_B$ is a total derivative in time. Keeping the leading quadratic terms, we obtain
\begin{equation}
S^{(2)}_{\delta \epsilon}
=
\int dt\,d\Omega_2
\left[
4B\epsilon^2(\delta\epsilon)^2
+
2K'(\mu)\epsilon\,\delta\epsilon\,\dot{\pi}_B
\right]
+
O(\epsilon^2\dot{\pi}_B^2)\,,
\label{ActionFluctEpsilon}
\end{equation}
We point out that the first term in \eqref{ActionFluctEpsilon} originates from the $O(\epsilon^4)$ contribution to the on-shell action. Therefore, although we are considering an action quadratic in $\delta\epsilon$, it receives contributions from higher orders in the perturbative expansion of the boson star background. In particular, the $B\epsilon^4$ term produces a contribution proportional to $\epsilon^2(\delta\epsilon)^2$ (so also from metric fluctuations). This should not be confused with a higher derivative correction: it contributes at the same two-derivative order in the Goldstone action, but originates from a higher order in the expansion of the background in $\epsilon$.
Using \eqref{BSdeltaEpsilon}, together with \eqref{StarPar} and \eqref{B}, we find
$\delta\epsilon=-(\pi qL^2/16B\epsilon)\dot{\pi}_B+O(\epsilon\dot{\pi}_B)$. Moreover, since $\mu-\mu_c=O(\epsilon^2)$, we can write $K'(\mu)=K'(\mu_c)+O(\epsilon^2)$, with $K'(\mu_c)=\pi qL^2/4$ from \eqref{eq:chargeExpansionK}. Substituting these relations into \eqref{ActionFluctEpsilon}, we obtain
\begin{equation}
S^{(2)}_{\delta \epsilon}
=
-\frac{\pi^2q^2L^4}{64B}
\int dt\,d\Omega_2\,\dot{\pi}_B^2
=
\frac{1}{2}
\int dt\,d\Omega_2\,
\frac{dQ}{d\mu}\,
\dot{\pi}_B^2
+
O(\epsilon^2\dot{\pi}_B^2),
\label{FullTangentTemporalAction}
\end{equation}
where in the second equality we used the expansions of $Q$ and $\mu$ in \eqref{StarPar}, which give $dQ/d\mu=-\pi^2q^2L^4/(32B)+O(\epsilon^2)$.

Equation \eqref{FullTangentTemporalAction} precisely agrees with the temporal action obtained in \eqref{TemporalSurfaceAction}. In contrast to the derivation leading to \eqref{TemporalSurfaceAction}, however, the displacement used here follows the complete backreacted boson star solution and therefore includes the induced variation of the metric. This agreement shows that keeping the metric fixed in the fluctuation analysis does not miss any additional contribution to the temporal kinetic term at leading order. The metric response is already encoded in the coefficient $B$ of the backreacted on-shell action, while further contributions enter only at $O(\epsilon^2\dot{\pi}_B^2)$.

We next turn to the spatial contribution. Using the third equation in \eqref{EOMfluctEpsilon} directly in the spatial terms of \eqref{ReducedQuadraticAction}, we obtain
\begin{equation}
 S_{i,\rm fluct}^{(2)}
 =
 -\frac12
 \int dt\,d\Omega_2\,
 \left[
 \sqrt{\frac{f}{h}}\,
 \gamma^{ij}
 \left(\delta A_i+\partial_i\pi\right)
 \left(\delta A_j+\partial_j\pi\right)'
 \right]_{r=0}^{r=\infty}.
\label{SpatialBoundaryAction}
\end{equation}
At the center, the regularity of the fluctuations implies that the angular
components $\delta A_i+\partial_i\pi$ are $O(r)$ and their radial
derivatives are $O(1)$. Since $\sqrt{f/h}$ is finite at $r=0$ by
\eqref{starSolCore}, the lower endpoint contribution in
\eqref{SpatialBoundaryAction} vanishes.

At the AdS boundary, we take the asymptotic limit introduced in \eqref{AsymptoticMetric}.
Comparing the third equation in \eqref{EOMfluctEpsilonAsymptotic} with
the second equation in \eqref{BackgroundEOMAsymptotic}, we see that
$\delta A_i+\partial_i\pi$ and $\psi$ obey the same asymptotic radial
equation. Motivated by the construction of \cite{Esposito:2016ria},
we choose the asymptotic solution for which $\delta A_i+\partial_i\pi$
agrees with $C_i(x)\psi(r)$ through order $1/r$. Imposing $\delta A_i(\infty,x)=0$
and using $\pi(\infty,x)=\pi_B(x)$ together with $\psi(\infty)=\mu$
from \eqref{StarPar}, we find $C_i(x)=\partial_i\pi_B(x)/\mu$. Hence,
\begin{equation}
\delta A_i(r,x)+\partial_i\pi(r,x)
=\frac{\psi(r)}{\mu}\,\partial_i\pi_B(x),
\qquad r\to\infty \,.
\label{deltaAiSpatialSolution}
\end{equation}
Since $\psi(r)=\mu-Q/r+\cdots$, our choice in
\eqref{deltaAiSpatialSolution} fixes the coefficient of $1/r$ to be
$-(Q/\mu)\partial_i\pi_B$.

We note that the asymptotic analysis leaves the profile of the spatial fluctuation
deep in the bulk undetermined. In particular, it is unclear whether
the low-energy expansion introduced in Subsection~\ref{sec:Fluctuations}
remains valid all the way to the center. For a flat boundary, the
authors of \cite{Esposito:2016ria} point out that terms of higher
order in boundary derivatives can become important in the interior.
They nevertheless note that taking the low-energy
limit before or after removing a radial IR cutoff gives the same
boundary action.

In our case, the situation is more subtle because the spatial
fluctuation $\delta A_i+\partial_i\pi$ and $\psi$ obey the same
radial equation only near the AdS boundary. We therefore assume that, in the low-energy limit, the spatial fluctuation is regular at $r=0$ and that the coefficient of its $1/r$ term in the asymptotic expansion at the AdS boundary is given by \eqref{deltaAiSpatialSolution}. Establishing that
these two conditions are compatible would require matching the
asymptotic solution to the fluctuation profile in the interior,
which our perturbative construction does not determine. Nevertheless, the result of \cite{Esposito:2016ria} suggests that a breakdown of the low-energy expansion in the interior need not affect the boundary action.

With these assumptions, the spatial contribution to the on-shell action \eqref{SpatialBoundaryAction} is entirely determined by boundary terms. Regularity of the spatial fluctuations ensures that the contribution at $r=0$ vanishes. We are therefore left with the contribution at the AdS boundary, which depends only on the asymptotic $1/r$ coefficient. Assuming that the asymptotic behavior in \eqref{deltaAiSpatialSolution} is compatible with a regular solution in the interior, we can evaluate this contribution without knowing the full radial profile of the fluctuations.

With these assumptions, the radial constraint \eqref{RadialConstraintFluct} gives
$\delta F_{ri}=\partial_r(\delta A_i+\partial_i\pi)$. Using
\eqref{deltaAiSpatialSolution} and $r^2\psi'(r)\to Q$ from
\eqref{StarPar}, we obtain the flux at the AdS boundary,
\begin{equation}
r^2\,\delta F_{ri}(r,x)
\longrightarrow \frac{Q}{\mu}\,\partial_i\pi_B(x)\,,
\qquad r\to\infty\,.
\label{SpatialdeltaF}
\end{equation}
Since $r^{-2}\sqrt{f/h}\to L^{-2}$ by \eqref{AsymptoticMetric},
substituting \eqref{SpatialdeltaF} into \eqref{SpatialBoundaryAction}
gives
\begin{equation}
\begin{split}
S_{i,\rm fluct}^{(2)}
&=-\frac12\int dt\,d\Omega_2\,
\left[
\sqrt{\frac{f}{h}}\,
\frac{\psi\psi'}{\mu^2}\,
\gamma^{ij}\partial_i\pi_B\partial_j\pi_B
\right]_{r\to\infty}
\\
&=-\frac12\int dt\,d\Omega_2\,
\frac{Q}{\mu L^2}\,
\gamma^{ij}\partial_i\pi_B\partial_j\pi_B.
\end{split}
\label{SpatialSurfaceAction}
\end{equation}

Combining the temporal contribution \eqref{TemporalSurfaceAction} with the spatial contribution \eqref{SpatialSurfaceAction}, we obtain the quadratic effective action for the boundary Goldstone mode,
\begin{equation}
S_{\rm \pi}^{(2)}
=
\frac12\int dt\,d\Omega_2
\left[
\frac{dQ}{d\mu}\,\dot\pi_B^{\,2}
-\frac{Q}{\mu L^2}\,
\gamma^{ij}\partial_i\pi_B\partial_j\pi_B
\right].
\label{GoldstoneAction}
\end{equation}
The temporal kinetic coefficient is given by the charge susceptibility $dQ/d\mu$, evaluated along the family of boson star solutions at fixed couplings and boundary metric. As discussed above, this automatically incorporates the gravitational backreaction associated with a homogeneous variation of the star's charge. The spatial coefficient $Q/(\mu L^2)$ is obtained by substituting the asymptotic relation \eqref{deltaAiSpatialSolution} into the boundary term \eqref{SpatialBoundaryAction}, under the matching assumption discussed above.

Finally, we point out that amplitude fluctuation $\delta\rho$ enters the derivation of the
temporal coefficient. To study its own dynamics and its mixing with the
Goldstone mode, one would need to retain $\delta\rho$ as an independent
field in the quadratic action.

\subsection{Holographic speed of sound}
\label{sec:SoundSpeed}

The equation of motion following from the Goldstone action \eqref{GoldstoneAction} is
\begin{equation}
 \frac{dQ}{d\mu}\,\ddot\pi_B
 -\frac{Q}{\mu L^2}\nabla_{S^2}^2\pi_B=0.
\label{GoldstoneEquationOfMotion}
\end{equation}
The spatial dependence of the Goldstone mode can be expanded in spherical harmonics on $S^2$,
\begin{equation}
 \pi_B(t,\Omega)=e^{-i\omega t}Y_{\ell m}(\Omega)\,,
\label{GoldstoneSphericalHarmonics}
\end{equation}
with $-\nabla_{S^2}^2Y_{\ell m}=\ell(\ell+1)Y_{\ell m}$. Substituting \eqref{GoldstoneSphericalHarmonics} into \eqref{GoldstoneEquationOfMotion}, we find
\begin{equation}
 \omega_\ell^2
 =c_s^2\,\frac{\ell(\ell+1)}{L^2}
 \qquad \text{with}\qquad
 c_s^2
 =\frac{Q}{\mu\,dQ/d\mu}.
\label{GoldstoneSoundSpeedGeneral}
\end{equation}
This reproduces the standard thermodynamic expression for the sound
speed. We can therefore compute $c_s^2$ from the relation between the
charge and the chemical potential evaluated along the boson star
solutions.
The derivative $dQ/d\mu$ follows directly from the boson star solution. Using the expansions of $Q$ and $\mu$ in \eqref{StarPar}, we write $dQ/d\mu=(dQ/d\epsilon)/(d\mu/d\epsilon)$ and obtain
\begin{equation}
 \frac{dQ}{d\mu}
 =
 \frac{2\pi q^2L}
 {5q^2-4\kappa^2/L^2+2\lambda}
 +O(\epsilon^2).
\label{GoldstoneSusceptibility}
\end{equation}
Provided the denominator is non-zero, we notice that the charge susceptibility remains finite as $\epsilon\rightarrow0$, even though the charge itself vanishes.
Using \eqref{GoldstoneSusceptibility} in \eqref{GoldstoneSoundSpeedGeneral}, together with $\mu=2/(qL)+O(\epsilon^2)$ and $Q=\frac{\pi qL^2}{4}\epsilon^2+O(\epsilon^4)$ from \eqref{StarPar}, we obtain
\begin{equation}
 c_s^2
 =
 \frac{L^2}{16}
 \left(
 5q^2-\frac{4\kappa^2}{L^2}+2\lambda
 \right)\epsilon^2
 +O(\epsilon^4).
\label{GoldstoneSoundSpeedEpsilon}
\end{equation}
Since $Q=O(\epsilon^2)$ from \eqref{StarPar}, the sound speed is parametrically small in the perturbative regime.

The same result can be written directly in terms of the charge. Eliminating $\epsilon$ using the leading expression for $Q$ in \eqref{StarPar}, we obtain
\begin{equation}
 c_s^2
 =
 \frac{Q}{4\pi q}
 \left(
 5q^2-\frac{4\kappa^2}{L^2}+2\lambda
 \right)
 +O(Q^2)
 =\frac{2\pi L}{q}\,\gamma\,Q+O(Q^2)\,.
\label{GoldstoneSoundSpeedCharge}
\end{equation}
For positive $Q$, the sign of the leading contribution to $c_s^2$ is therefore the same as the sign of $\gamma$. 
Since $Q/q=n/(4\pi)>0$, positive self-binding energy
implies, for sufficiently small charge,
\begin{equation}
  \gamma>0 \qquad\Longrightarrow\qquad c_s^2>0 \,.
\end{equation}
For $\gamma>0$ and fixed couplings, $c_s^2$ vanishes linearly with
$Q$ as $Q\to 0$. Within the two-derivative description, the small
sound speed therefore makes the Goldstone frequency parametrically
smaller than $L^{-1}$ at fixed nonzero angular momentum.
For $\gamma<0$ and sufficiently small charge, the two-derivative
Goldstone action predicts $\omega_\ell^2<0$ for nonzero angular momentum.
Whether this growing mode persists in the full boson star spectrum
requires a complete analysis of the coupled scalar, gauge and metric
fluctuations. Finally, the case $\gamma=0$ deserves separate consideration. Since the term linear in $Q$ vanishes, determining the sign of $c_s^2$
generally requires going to higher orders in $Q$. For BPS states,
the self-binding energy vanishes to all orders, as discussed
in~\cite{Aharony:2021mpc,Andriolo:2022hax}. A possible connection
between the boson stars studied here and supersymmetric configurations
lies beyond the scope of this work and deserves a separate investigation.

\subsection{Regimes of validity: double scaling and large charge}
\label{sec:GoldstoneValidity}

We now determine the temporal kinetic coefficient $f_{\pi_B}$ of the Goldstone mode in the phase convention of \eqref{PhiFluctuation}. Using the effective action \eqref{GoldstoneAction} and the boundary volume element $d^3x=L^2\,dt\,d\Omega_2$, we obtain
\begin{equation}
f_{\pi_B}^2
=\frac{1}{L^2}\frac{dQ}{d\mu}
=\frac{q^2}{4\pi L^2}\frac{dn}{d\mu_n}
=\frac{q^2}{4\pi L^2\gamma}+O(\epsilon^2).
\label{GoldstoneDecayConstant}
\end{equation}
Here we used the susceptibility \eqref{GoldstoneSusceptibility}, the occupation number \eqref{OccupationNumber}, the chemical potential per scalar quantum $\mu_n=q\mu$, and the self-binding coefficient \eqref{BindingEnergy}. The decay constant associated with the phase $\theta=q\pi_B$, of period $2\pi$, is $f=f_{\pi_B}/|q|$.

The temporal kinetic term has the correct sign for $f_{\pi_B}^2>0$, which at leading order is equivalent to $\gamma>0$. For positive $Q$ and $\mu$, this condition also implies $c_s^2>0$ through \eqref{GoldstoneSoundSpeedGeneral}. Thus, the temporal kinetic coefficient and the sound speed are both related to the charge susceptibility and, equivalently, to the self-binding energy. However, we point out that the positivity of the temporal kinetic term alone does not establish the validity of a local effective theory containing only the Goldstone mode. This also requires control over the remaining bulk fluctuations.

To identify a regime in which the boson star has a large occupation number while remaining perturbatively controlled, we now consider a double-scaling limit involving the large-$N$ expansion and the scalar condensate amplitude.

We first introduce the following large-$N$ parametrization of the action \eqref{mainaction}:
\begin{equation}\label{LargeNParameter}
N=\frac{L}{\kappa},\qquad
e=Nq,\qquad
\bar\lambda=N^2\lambda,\qquad
a_\mu=\frac{A_\mu}{N},\qquad
\varphi=\kappa\Phi.
\end{equation}
Defining $f_{\mu\nu}=\partial_\mu a_\nu-\partial_\nu a_\mu$, the action becomes
\begin{equation}\label{eq:rescaledHolographicAction}
S=\frac{N^2}{L^2}\int d^4x\sqrt{-g}\left[
\frac12\left(R+\frac6{L^2}\right)
-\frac{L^2}{4}f_{\mu\nu}f^{\mu\nu}
-|(\partial_\mu-iea_\mu)\varphi|^2
-m^2|\varphi|^2
-\frac{\bar\lambda}{L^2}|\varphi|^4
\right].
\end{equation}
The overall normalization in \eqref{eq:rescaledHolographicAction} shows that the large-$N$ limit corresponds to the semiclassical limit of the bulk theory. We therefore consider
\begin{equation}
N\longrightarrow\infty,
\qquad e,\bar\lambda\ \text{fixed}.
\label{LargeNLimit}
\end{equation}
In this limit, bulk quantum corrections are suppressed, while the rescaled gauge and scalar couplings remain finite.

Importantly, the perturbative parameter of the boson star must also be expressed in terms of the rescaled scalar field $\varphi$. We can define
\begin{equation}\label{eq:RescaledAmplitude}
\delta=\kappa\epsilon=\frac{\epsilon L}{N}.
\end{equation}
For fixed $e$ and $\bar\lambda$, the perturbative expansion of the boson star is organized in powers of $\delta$. Using \eqref{StarPar}, its occupation number becomes
\begin{equation}\label{CFTChargeScaling}
n=\frac{4\pi Q}{q}
=\pi^2N^2\delta^2\left[1+O(\delta^2)\right].
\end{equation}
This relation shows that the boson star can be highly occupied even when its gravitational backreaction is perturbatively small.
Requiring both $n\gg1$ and $\delta\ll1$, we obtain the double-scaling window
\begin{equation}\label{GoldstoneLargeChargeWindow}
N^{-1}\ll\delta\ll1
\qquad\Longleftrightarrow\qquad
1\ll\epsilon L\ll N
\qquad\Longrightarrow\qquad
1\ll n\ll N^2.
\end{equation}
The large-$N$ limit therefore allows a boson star with a large occupation number and parametrically small backreaction. In this regime, bulk quantum corrections are suppressed by $1/N^2$. If the boson star is described by a coherent state, its relative occupation-number fluctuations are also suppressed by $1/\sqrt n$.

The occupation number $n$ also determines the charge of the corresponding state in the dual CFT. In the normalization where the boundary current is sourced by $a_\mu=A_\mu/N$, each scalar carries charge $e=Nq$. The total CFT charge is therefore
\begin{equation}\label{eq:normalizedCFTCharge}
Q_{\rm CFT}=en=4\pi NQ.
\end{equation}
Thus, for fixed $e$, a large occupation number also corresponds to a large CFT charge.

Using \eqref{LargeNParameter}, we can now express the self-binding coefficient \eqref{BindingEnergy}, the Goldstone kinetic coefficient \eqref{GoldstoneDecayConstant}, and the chemical potential per scalar quantum as
\begin{equation}
\begin{split}
\gamma
&=\frac{5e^2-4+2\bar\lambda}{8\pi^2N^2L},\\
f_{\pi_B}^2
&=\frac{2\pi e^2}{L(5e^2-4+2\bar\lambda)}
\left[1+O(\delta^2)\right],\\
\mu_n
&=\frac2L+\frac{5e^2-4+2\bar\lambda}{8L}\delta^2
+O(\delta^4/L).
\end{split}
\label{eq:largeNInteractionAndPhase}
\end{equation}
We note that, at fixed $e$ and $\bar\lambda$, the self-binding coefficient scales as $N^{-2}$. For the compact Goldstone phase, the kinetic coefficient instead satisfies
\begin{equation}
\frac{Lf_{\pi_B}^2}{q^2}
=\frac{2\pi N^2}{5e^2-4+2\bar\lambda}
\left[1+O(\delta^2)\right] \qquad \Longrightarrow \qquad L f^2 \gg 1\,,
\end{equation}
where we used the definition $f^2=f_{\pi_B}^2/q^2$.

For $5e^2-4+2\bar\lambda>0$ of order one, the decay constant associated with the phase grows linearly with $N$. The semiclassical limit therefore realizes a parametrically large Goldstone decay constant.
We point out that this scaling is precisely the large-$f$ regime given in \eqref{largef}. This regime is particularly relevant for understanding spontaneous symmetry breaking on the compact spatial manifold $S^2$. It is well known that at finite volume, an exact charge eigenstate cannot spontaneously break a global $U(1)$ symmetry. Nevertheless, as discussed in Appendix B of \cite{Gaume:2020bmp}, a symmetry-breaking description can emerge semiclassically when states with different phases have exponentially suppressed overlaps. In our case, approximating the boson star as a coherent state of the lowest scalar mode, we consider two states with phases $\theta$ and $\theta+\alpha$, where $\alpha$ denotes their relative $U(1)$ phase. Their overlap is
\begin{equation}
|\langle\theta|\theta+\alpha\rangle|=e^{-n(1-\cos\alpha)}\,,
\end{equation}
where $n=\pi^2N^2\delta^2[1+O(\delta^2)]\gg1$ in the double-scaling regime \eqref{GoldstoneLargeChargeWindow}. Moreover, the phase $\theta=q\pi_B$ behaves as a quantum rotor with moment of inertia
\begin{equation}
I=4\pi L^2f^2=\gamma^{-1}[1+O(\delta^2)].
\end{equation}
From \eqref{eq:largeNInteractionAndPhase} it follows that the corresponding energy splittings are of order $1/(N^2L)$ (this is the Anderson tower of rotor modes). 

From this analysis one may conclude that finite volume effects do not obstruct an approximately symmetry breaking description of the boson star.
Nevertheless, we stress again that this result does not by itself guarantee the validity of a local effective theory containing only the Goldstone mode. Such a description also requires control over the radial and angular fluctuation spectrum, including the Maxwell and metric sectors. Moreover, when $\gamma=0$, the leading self-binding coefficient vanishes, and higher-order interactions must be included.
Finally, we also mention that the analysis above applies to the truncated action \eqref{mainaction}. In a more general bulk effective field theory, higher-order scalar interactions and higher-derivative operators must be sufficiently suppressed to preserve the perturbative expansion. These are additional assumptions on the effective theory and do not follow from the large-$N$ field redefinitions alone.

\vskip 20pt
	\noindent {\bf Acknowledgements:} We are especially grateful to Eran Palti for many valuable discussions during the early stages of this work. We also thank Antonio Amariti, Ivano Basile, Alberto Castellano, Matilda Delgado, Giuseppe Dibitetto, Rashmish Mishra, Lisa Randall for useful discussions and comments. NP would like to thank the hep-th groups at Harvard University, IAFE at the University of Buenos Aires, University of Turin, and the Institute for Theoretical Physics at the University of Bern for their warm hospitality during various stages of this work.

\bibliographystyle{jhep}
\bibliography{AdS-WGC}

\end{document}